\documentclass{aa}  

\usepackage{graphicx}
\usepackage{txfonts}
\usepackage{lipsum}
\usepackage{lscape}             
\usepackage{placeins}           
                                
\usepackage{color}

\newcommand{\teff}{$T_{\rm eff}$}
\newcommand{\logg}{$\log g$}
\newcommand{\vsini}{$v\sin i$}

\newcommand{\feh}{[Fe/H]}
\newcommand{\kms}{km\,s$^{-1}$}
\newcommand{\rotfit}{{\tt ROTFIT}}

\begin{document}
   \title{Revisiting the nature of two giants with undepleted lithium abundances in the open cluster Trumpler\,20\thanks{Based on observations collected at the European Organisation for Astronomical Research in the Southern Hemisphere under ESO programmes 099.D-0052 and 188.B-3002.}}


   \author{R.~Smiljanic\inst{1}
        \and S.~\"Ozdemir\inst{1}
        \and J.~E.~Mart\'{\i}nez Fern\'andez\inst{1}
        \and A.~Drazdauskas\inst{2}
        \and A.~Frasca\inst{3}
        \and \v{S}.~Mikolaitis\inst{2}
        \and M.~Ambrosch\inst{2}
        \and C.~Viscasillas V\'azquez\inst{2}
        \and B.~Bale\inst{2}
        \and B.~\'Curjuri\'c\inst{2}
        \and V.~Bagdonas\inst{2}
        \and H.~Ernandes\inst{1}
        \and G.~Tautvai\v{s}ien\.{e}\inst{2}
        \and A.~Bragaglia\inst{4}
        \and L.~Magrini\inst{5}
        \and S.~Randich\inst{5}
        }

    \authorrunning{Smiljanic et al.}
    \titlerunning{Nature of two giants with undepleted lithium in Trumpler~20}

   \institute{
   Nicolaus Copernicus Astronomical Center, Polish Academy of Sciences, ul. Bartycka 18, 00-716, Warsaw, Poland\\
              \email{rsmiljanic@camk.edu.pl}
         \and
    Vilnius University, Faculty of Physics, Institute of Theoretical Physics and Astronomy, Saul\.etekio av. 3, 10257 Vilnius, Lithuania
    \and
    INAF – Osservatorio Astrofisico di Catania, via S. Sofia, 78, 95123 Catania, Italy
    \and
    INAF – Osservatorio di Astrofisica e Scienza dello Spazio, via P. Gobetti 93/3, 40129 Bologna, Italy
    \and
    INAF -- Osservatorio Astrofisico di Arcetri, Largo E. Fermi, 5, 50125 Firenze, Italy
    }

   \date{Received XX XX 20XX}

 
  \abstract
   {A previous study of lithium in 38 giants of Trumpler\,20 found that most are Li-depleted with A(Li) $\leq 0.77$~dex. Two giants stood out with A(Li) $\sim$ 1.20--1.30~dex: one in the luminosity bump (star MG 591) and one close to the red clump (star MG 340).}
   {Our aim is to clarify the nature of these stars and understand why only two of 38 stars with a similar mass, composition, and evolutionary stage show a relatively high photospheric Li abundance.} 
   {We performed a differential analysis of the two giants with high Li against two cluster stars of a similar evolutionary stage with depleted Li. We determined the abundances of C and N and the $^{12}$C/$^{13}$C ratio to study their internal mixing history. We searched for signs of magnetic activity in the Ca\,H and K lines and of infrared excess in their spectral energy distributions.}
   {The giants with high Li show no signs of extra mixing. They have higher $^{12}$C/$^{13}$C ratios than the Li-poor giants, but with values exceeding model predictions for the first dredge-up. All four stars show similarly weak to moderate chromospheric activity, suggesting that magnetic fields are likely not connected to the mixing differences. The abundance of Li in Li-depleted giants suggests stronger effects of rotation-induced mixing than their C/N and $^{12}$C/$^{13}$C ratios. Since only Li-depleted stars have a clear infrared excess, their Li depletion may result from thermohaline mixing triggered by the accretion of planetary material. The C/N ratios of the giants near the red clump suggest that they have not completed the first dredge-up and are still on the first ascent of the red giant branch.} 
  {We suggest that the apparent dual clump in Trumpler\,20 is due to a mixture of first-ascent giants and some true red clump giants. The high $^{12}$C/$^{13}$C ratios in the stars with high Li require further dedicated modelling to be understood. An extension of our analysis to all giants in the cluster would make it a key benchmark for testing stellar evolution models.}


   \maketitle
   \nolinenumbers

\section{Introduction}

The Trumpler\,20 open cluster \citep{Trumpler1930}, estimated to be between 1.35 and 1.66~Gyr old \citep{Donati2014}, shows an extended main-sequence turn-off and a densely populated red clump (RC) region \citep{Platais2008, Seleznev2010, PenaRamirez2021}. Located towards the inner disc, 7.2\;kpc from the Galactic centre along a line of sight that crosses the Carina spiral arm, it is affected by significant differential reddening that broadens its turn-off \citep{Platais2012, Donati2014}. Interestingly, Trumpler\,20 may be one of the few open clusters that hosts a pulsar \citep{Zhang2025}. It also contains a star enriched in Eu \citep[GES J12390476-6041475,][]{VanderSwaelmen2023}, which is projected in the sky in close proximity to the pulsar, hinting at a possible connection. Trumpler\,20 has a metallicity slightly higher than the Sun \citep{Randich2022} and likely migrated from the solar region to its current inner-disc position \citep{Viscasillas2022}.

The cluster seems to exhibit a double RC \citep{Carraro2010, Seleznev2010}, a feature also seen in a few other intermediate-age clusters such as NGC\,752 \citep{Mermilliod1998}, NGC\,7789, NGC\,5822, and NGC\,2660 \citep{Girardi2000}, all located in the Milky Way, and NGC\,419, which belongs to the Small Magellanic Cloud \citep{Girardi2009}. The double RC is an extension of the main concentration of stars towards slightly bluer colours. This feature can be explained by the simultaneous presence of low-mass stars that experienced the helium flash with stars that are massive enough to avoid it \citep{Girardi2016}. A double RC could arise from an age difference of $\sim$ 0.1 Gyr between stars \citep{Girardi2009}; however, such an age difference has not been detected in Trumpler 20 \citep{Platais2012, Donati2014}. An alternative explanation calls for non-standard differential mass loss to create star-to-star mass differences of $>0.1$\,M$_{\odot}$ \citep{Dresbach2023}. Evolutionary effects from an initial spread in rotation during the main sequence may also be connected to the double RC phenomenon \citep{Martinelli2025, Anthony-Twarog2026}.

As part of the \textit{Gaia}-ESO large spectroscopic survey \citep{Gilmore2022, Randich2022}, 38 evolved Trumpler\,20 member stars were observed at a high resolution \citep{Bragaglia2022} using the FLAMES \citep[Fibre Large Array Multi Element Spectrograph,][]{Pasquini2002} instrument and its fibre connection to UVES \citep[Ultraviolet and Visual Echelle Spectrograph,][]{Dekker2000}. The lithium abundances of these stars, derived for the fourth \textit{Gaia}-ESO internal data release \citep{Franciosini2022}, were discussed in \citet{Smiljanic2016}. Although only upper limits of Li abundance were available for most of the giants, two of them stood out with detected abundances at the level of A(Li) $\sim$ 1.50~dex: stars MG\,340 and MG\,591\footnote{Following the numbering system of \citet{2005ApJS..161..118M}.}. They were shown to be 0.3 and 0.8~dex richer in Li than stars of a similar temperature. In the final \textit{Gaia}-ESO public data release \citep{Hourihane2023, Worley2024}, the Li abundances of MG\,340 and MG\,591 were revised to A(Li) = 1.28 and A(Li) = 1.20, respectively.

To explain these two giants, \citet{Smiljanic2016} proposed that extra mixing events, which deplete the surface Li abundance beyond normal expectations, were inhibited. Extra mixing is a generic term used to refer to different stellar mixing processes than standard convection (such as rotation-induced mixing and overshooting). Extra mixing processes are needed to explain, for example: i) the observed depletion of Li and Be abundances in low-mass stars in the main-sequence and subgiant phases \citep[rotation-induced mixing, see e.g.][and references therein]{Dumont2023, Buldgen2025, Reggiani2025, Yang2025, CharbonnelPrantzos2026}; and ii) the changes in the abundances of C and N and the decrease in the carbon isotopic ratio ($^{12}$C/$^{13}$C) of low-mass giants, which are seen at the red giant branch (RGB) luminosity bump \citep[most likely thermohaline mixing, see e.g.][and references therein]{Lagarde2019, Lagarde2024, Shetrone2019, Aguilera-Gomez2023, McCormick2023}.

Although extra mixing processes seem to be the norm in low-mass stars, there have been suggestions that they are not ubiquitous. \citet{CharbonnelDoNascimento1998}, reviewing observations of carbon isotopic ratios, estimated that about 4\% of low-mass giants do not experience extra mixing on the RGB. The lack of extra mixing would also be needed to explain the level of detected $^{3}$He abundance in some planetary nebulae, as extra mixing should have destroyed this isotope during the RGB \citep[see e.g.][]{Galli1997, Lagarde2012He3}\footnote{However, we note that \citet{Balser2022} have recently questioned the previous detections of $^{3}$He in planetary nebulae.}. 

\citet{CharbonnelZahn2007} proposed that the $^{3}$He observations could be explained if magnetic fields inhibit the effects of thermohaline mixing during the RGB luminosity bump \citep[see e.g.][and references therein]{charbonnel-zahn, Garaud2019, Fraser2022}. In this scenario, giants skipping the extra mixing descend from chemically peculiar Ap-type main-sequence stars, which constitute between 1.5--3.0\% of A-type stars \citep{Power2007,Sikora2019}. \citet{Smiljanic2016} noted that: i) these fractions agree with finding one or two stars without extra mixing among 40 giants in Trumpler\,20 ($\sim$2.5--5\%); and ii) the expected mass of Trumpler\,20 giants ($\sim$1.8 M$_{\odot}$) matches the mass of A-type stars during the main sequence ($\sim$1.7--2.5 M$_{\odot}$).  Thus, they proposed that the Li anomaly in MG\,340 and MG\,591 could be the result of extra mixing inhibition. As an alternative, \citet{AguileraGomez2016} suggested that planet accretion could also be responsible for the higher Li abundance of these stars. 

In this work, we present new spectroscopic data for the stars MG\,340 and MG\,591 in Trumpler\,20 obtained with the aim of re-discussing their evolutionary stage and better understanding their nature and the possible origins of their Li anomaly. In particular, lithium abundances and carbon isotopic ratios are powerful tracers of mixing phenomena and together can be used to investigate the origins of possible Li enhancement seen in giant stars \citep[e.g.][]{Gilroy1989, Kumar2011, BocekTopcu2016, Aguilera-Gomez2023, Flaulhabe2026, Holanda2026}. The new data are described in Sect. \ref{sec:data}. In Sect. \ref{sec:analysis}, we present our analysis of these data, including the precise determination of atmospheric parameters, the search for signs of magnetic activity in the Ca\,H and K lines, and the determination of abundances of Li, C, and N, and of the carbon isotopic ratio, $^{12}$C/$^{13}$C. The results are discussed in Sect. \ref{sec:discussion} and a summary of our investigation is presented in Sect. \ref{sec:summary}.

\begin{table*}
	\caption{Sample stars: identifications, coordinates, and \emph{Gaia} $G$-band magnitudes.}             
	\label{tab:ids}      
	\centering\small          
	\begin{tabular}{lcccccc}     
		\hline\hline       
            Star & RA         & Dec          &  GES ID   &  2MASS ID       & \textit{Gaia}                         &   $G$                  \\
& (deg)      & (deg)        &                    &   & DR3 source name                 &    (mag)               \\
\hline                    
MG\,292 & 189.76704783023 & $-$60.56670099937 & 12390409-6034001 & 12390411-6034001 & 6056576792827565056 & 12.978$\pm$0.003 \\
MG\,340 & 189.81565536725 & $-$60.57794280895 &  12391577-6034406 & 12391577-6034406 & 6056529616902139904 & 14.255$\pm$0.003 \\
MG\,399 & 189.99887185840 & $-$60.58533011712 & 12395973-6035072  & 12395975-6035072 & 6056530201017718144 & 14.141$\pm$0.003 \\
MG\,591 & 190.01872299674 & $-$60.61571668438 & 12400449-6036566  & 12400451-6036566 & 6056527001215561728 & 13.089$\pm$0.003 \\
		\hline                  
	\end{tabular}
	\tablefoot{The MG numbering system is from \citet{2005ApJS..161..118M}. Coordinates are at epoch J2016 from \textit{Gaia} EDR3.}
\end{table*}
\begin{table*}
	\caption{Astrometric data from \textit{Gaia}, heliocentric radial velocities from this work, membership probabilities from \citet{Jackson2022}, and final signal-to-noise ratio (S/N) per pixel of the spectra (co-added when needed) at $\sim$ 7970 \AA.}             
	\label{tab:prop}      
	\centering\small          
	\begin{tabular}{lccccccc}     
		\hline\hline       
            Star & Plx         & pm RA          &  pm DEC   & RUWE & RV   & memb.  & S/N \\
                 & (mas)      & (mas year$^{-1}$)  & (mas year$^{-1}$) &  & (km s$^{-1}$)      &    prob.   &  \\
\hline                    
MG292 & 0.2407$\pm$0.0165 & $-$7.164$\pm$0.014 & 0.207$\pm$0.015 & 1.136 & $-$40.45$\pm$0.12 & 0.9997 & 280 \\
MG340 & 0.2650$\pm$0.0179 & $-$7.009$\pm$0.016 & 0.211$\pm$0.018 & 1.100 & $-$40.22$\pm$0.09 & 0.9996 & 370 \\
MG399 & 0.2695$\pm$0.0163 & $-$7.092$\pm$0.015 & 0.122$\pm$0.017 & 0.964 & $-$41.84$\pm$0.08 & 0.9996 & 370 \\
MG591 & 0.2728$\pm$0.0119 & $-$7.021$\pm$0.010 & 0.154$\pm$0.012 & 0.983 & $-$40.21$\pm$0.12 & 0.9997 & 220 \\
		\hline                  
	\end{tabular}
\end{table*}
%

\section{Observational data}
\label{sec:data}

\begin{figure}[t]
    \centering
    \includegraphics[width=\columnwidth]{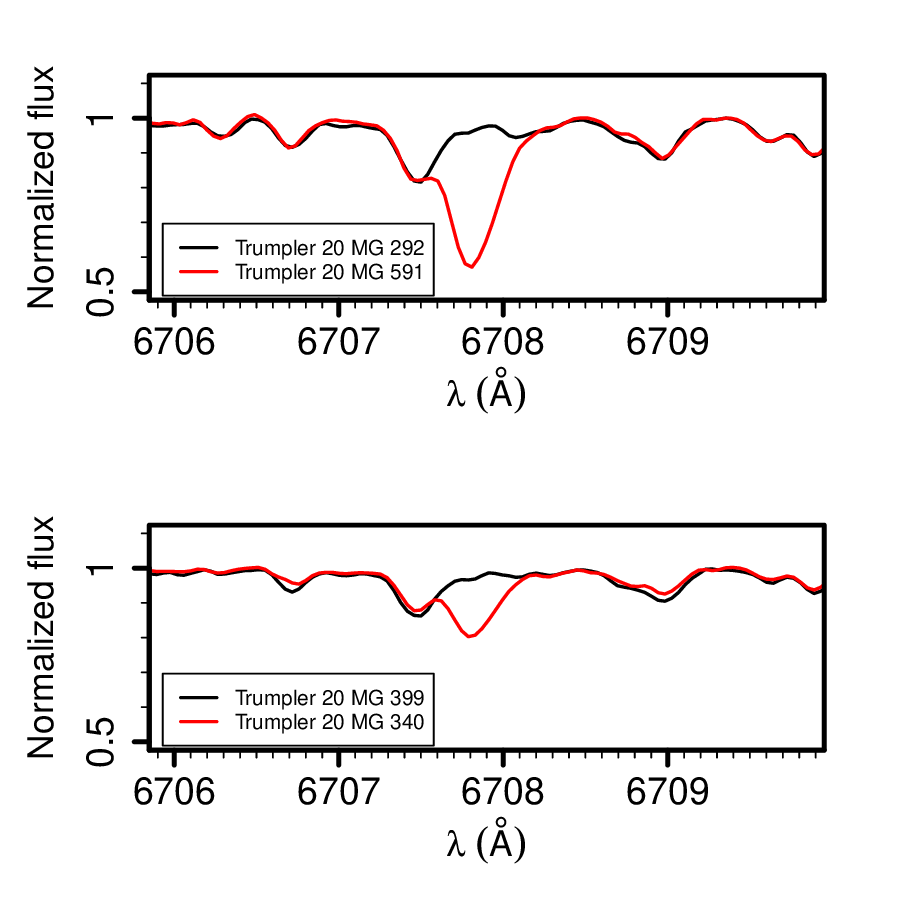}
    \caption{Comparison of the stellar spectra around the 6707.8\AA\ Li line.}
    \label{fig:li_comp}
\end{figure}

New observations were obtained for the two giants with anomalous Li abundances (MG\,340 and MG\,591) and for two Li-depleted giants for comparison (MG\,292 and MG\,399). The latter were selected for having atmospheric parameters similar to the stars of interest, as determined by the \emph{Gaia}-ESO survey. The new spectra were obtained with UVES on the Unit Telescope~2 of the Very Large Telescope (VLT) of the European Southern Observatory (ESO) at Cerro Paranal, Chile. The instrument was used with a dichroic setup to simultaneously obtain blue and red spectra centred at 390 and 760~nm, respectively, with resolution R $\sim$ 40\,000. The main motivation for the new observations was to extend the wavelength coverage to include the Ca\,H and K lines and the $^{13}$CN features around 8005 \AA, all of which are not present in any of the \emph{Gaia}-ESO UVES data. All data were reduced with the UVES pipeline within the ESO Reflex environment \citep{Freudling2013}. Figure~\ref{fig:li_comp} shows a comparison of the spectra of the similar stars around the Li line, illustrating the difference in Li abundance but overall similarity of the spectra.

   \begin{figure}
        \centering
        \includegraphics[width=9cm]{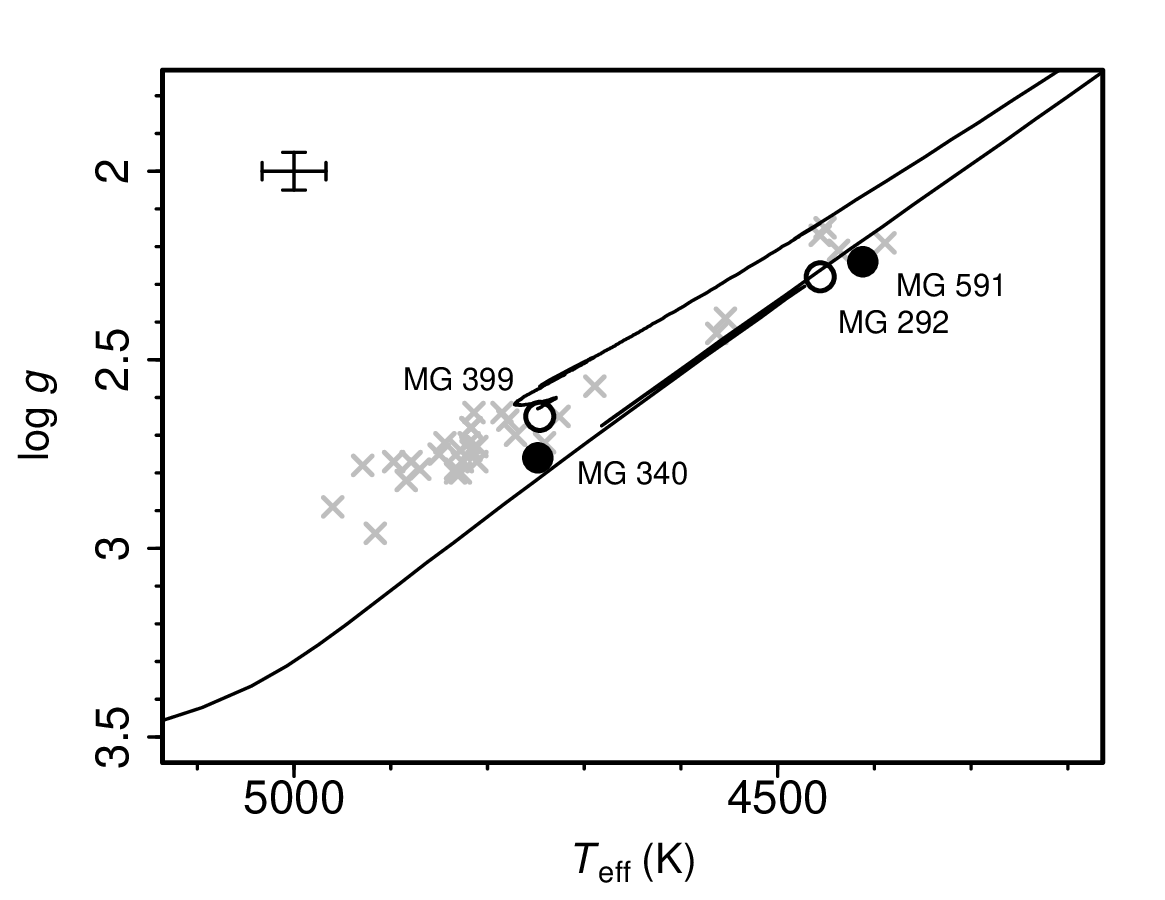}
        \caption{Kiel diagram for the giants in Trumpler\,20. Giants with \textit{Gaia}-ESO parameters are shown as grey crosses. The two giants with detected Li are shown as solid circles while the comparison stars are shown as open circles. The filled and named points are the four stars analysed here. The solid line is a PARSEC isochrone from \citet{parsecrot, Nguyen2025} with an age of 1.66~Gyr and [Fe/H] = +0.17 \citep{Donati2014}. On the top left, a typical error bar for the \emph{Gaia}-ESO results is shown ($\pm$33~K and $\pm$0.05~dex for $T_{\rm eff}$ and $\log\,g$, respectively).}
        \label{fig:kiel}
    \end{figure}


The identifications, coordinates, and \textit{Gaia} $G$ band magnitudes \citep{Riello2021} of the stars are given in Table~\ref{tab:ids}. Table~\ref{tab:prop} lists heliocentric radial velocities obtained using the \emph{fxcor} and \emph{rvcorrect} tasks part of the Image Reduction and Analysis Facility \citep[\textsc{IRAF},][]{Tody1986, Tody1993, Fitzpatrick2025}\footnote{\url{https://iraf.noirlab.edu/}}, astrometry made available in the Early Data Release~3 (EDR3) of \textit{Gaia} \citep{GaiaEDR3, Lindegren2021}, and membership probabilities derived by \citet{Jackson2022} using \textit{Gaia} data and radial velocities (RVs) of \textit{Gaia}-ESO. The four giants that were observed are high-probability members of Trumpler\,20 and the values of their \textit{Gaia} renormalised unit weight error (RUWE) are consistent with them being single stars. Our mean value of the cluster radial velocity, $-$40.68 $\pm$ 0.78~km\,s$^{-1}$ is in excellent agreement with the one found by \citet{Platais2012}, $-$40.60 $\pm$ 0.12~km\,s$^{-1}$, and the one by \citet{Donati2014}, which used \textit{Gaia}-ESO data, $-$40.26 $\pm$ 0.11~km\,s$^{-1}$.

Figure~\ref{fig:kiel} shows the 38 giants of Trumpler\,20 in the Kiel diagram. The parameters are those of the final public data release of \textit{Gaia}-ESO \citep{Hourihane2023} derived as described in \citet{Worley2024}, except for MG\,340 and MG\,591 for which we use the parameters derived in the differential analysis described in Sect.~\ref{sec:diff}. The star MG\,340 and its comparison object (MG\,399) are located close to the RC region of the cluster. Although based on spectroscopic values, the figure clearly shows the extended distribution of the stars close to RC. In any case, just on the basis of the position of the stars in this diagram, it is uncertain whether they are He-core burning stars at the RC phase or simply H-shell burning stars on their first ascent of the RGB (with the RC being more probable because of the longer time stars spend in this phase). The star MG\,591 and its comparison object (MG\,292) are more luminous. They could both be at the first ascent during or just leaving the RGB luminosity bump phase. The carbon isotopic ratio will be important in elucidating the evolutionary phases of these four stars (Sect.~\ref{sec:discussion}).

\section{Analysis}
\label{sec:analysis}

\begin{table*}[ht]
\begin{center}    
    \caption{Atmospheric parameters, effective temperature (\teff), surface gravity (\logg), metallicity ([Fe/H]), and microturbulence velocity ($\xi$), from \emph{Gaia}-ESO and the results of the differential analysis with the respective errors.}\label{tab:diff}
\begin{tabular}{cccccccccr}
\hline\hline
\noalign{\smallskip}
  ID   & \teff &  err & \logg  & err & \feh  & err & $\xi$ & err & Source   \\ 
   &  ~~(K) & (K)  &  &  & & & \multicolumn{2}{c}{(\kms)}  & \\  
\noalign{\smallskip}
\hline
\noalign{\smallskip}
 MG292 & 4456 & 34 & 2.28 & 0.05 & 0.09 & 0.04 & 1.63 & 0.08 &  \emph{Gaia}-ESO \\     
 MG340 & 4766 & 33 & 2.78 & 0.05 & 0.07 & 0.04 & 1.43 & 0.08 &  \emph{Gaia}-ESO \\  
 MG399 & 4746 & 32 & 2.65 & 0.05 & 0.13 & 0.04 & 1.50 & 0.08 & \emph{Gaia}-ESO \\ 
 MG591 & 4371 & 34 & 2.01 & 0.05 & 0.04 & 0.04 & 1.59 & 0.08 & \emph{Gaia}-ESO \\
 \hline
 MG340 & 4748 & 15 & 2.76 & 0.05 & 0.01 & 0.02 & 1.49 & 0.03 &  This work (differential) \\  
  MG591 & 4412 & 12 & 2.24 & 0.05 & 0.02 & 0.02 & 1.70 & 0.03 & This work (differential) \\ 
\noalign{\smallskip}
\hline
\end{tabular}
\end{center}
\end{table*}

\subsection{Differential analysis}\label{sec:diff}

We performed a line-by-line differential analysis to achieve high precision in the comparison of atmospheric parameters, effective temperature ($T_{\rm eff}$), surface gravity ($\log{g}$), metallicity ([Fe/H]), and microturbulence velocity ($\xi$). The stars with high lithium, MG\,591 and MG\,340, were analysed with respect to stars MG\,292 and MG\,399, respectively. For stars MG\,292 and MG\,399 we adopted the atmospheric parameters determined in the \emph{Gaia}-ESO Survey \citep{Hourihane2023, Worley2024} as a reference. Lines of \ion{Fe}{i} and \ion{Fe}{ii} and their atomic data are from the \emph{Gaia}-ESO line list \citep{Heiter2021}. For this analysis, we used our new spectra and also the previous data obtained by the \emph{Gaia}-ESO Survey. The spectra were cut into 100--200~\AA \ segments for normalisation using the \textsc{SUPPNet} code \citep{Rozanski2022}\footnote{\url{https://github.com/RozanskiT/suppnet}}. The equivalent widths were then measured with the \textsc{REvIEW} code \citep{McKenzie22}\footnote{\url{https://github.com/madeleine-mckenzie/REvIEW}} and the differential analysis, using iron line excitation and ionisation equilibria, was performed using the q2 code \citep{Ramirez2014}\footnote{\url{https://github.com/astroChasqui/q2}} that runs the 2019 version of the \textsc{MOOG} line analysis code \citep{MOOG2012}\footnote{\url{https://www.as.utexas.edu/~chris/moog.html}}. We adopted \textsc{MARCS} one-dimensional (1D) model atmospheres for this analysis \citep{Gustafsson2008}. The atmospheric parameters from \emph{Gaia-ESO} and those obtained for MG\,591 and MG\,340 in the differential analysis are listed in Table \ref{tab:diff}.

\subsection{Interstellar lines}\label{sec:ism}

\begin{figure}
        \centering
        \includegraphics[width=9cm]{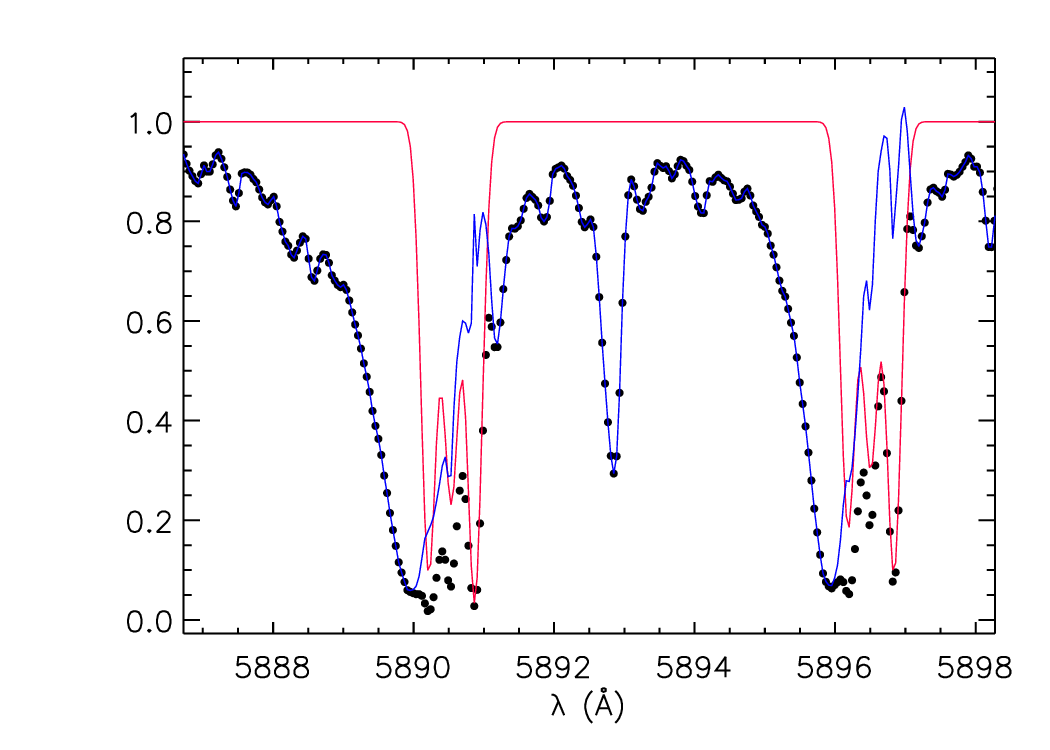}
        \caption{Spectra in the region of the \ion{Na}{i}\,D doublet. The UVES spectrum of MG\,591 is shown as black dots along with the simulated IS absorption components (red line) and the `corrected' spectrum (blue line).}
           \label{Fig:NaI_simul}%
    \end{figure}

The \ion{Na}{i}\,D doublet profiles (Fig.~\ref{Fig:NaI}) clearly reveal multiple interstellar (IS) components. We identified at least three distinct velocity components, labelled $IS_1$, $IS_2$, and $IS_3$, with velocities $RV_{IS_1}$ in the range 3--6\,\kms, $RV_{IS_2}$ from about $-15$ to $-10$\,\kms, and $RV_{IS_3}$ from $-28$ to $-25$\,\kms. We simulated the \ion{Na}{i} IS absorption profile for MG\,591 using three Gaussian components with a full width at half maximum (FWHM) of 13\,\kms\ and centres at 5.6, $-11.4$, and $-27.8$\,\kms\ (red line in Fig.~\ref{Fig:NaI_simul}). Dividing the observed spectrum by the synthetic template that reproduces the IS absorption largely removes the IS features. However, the corrected spectrum (blue line in Fig.~\ref{Fig:NaI_simul}) still exhibits some residuals in the red wing of the \ion{Na}{i} D$_1$ line.

The most prominent and redshifted component, $IS_1$, also appears in the \ion{Ca}{ii} H and K lines at a consistent velocity. In our sample, the chromospheric emission cores of the \ion{Ca}{ii} H and K lines are strongly asymmetric, with an average violet-to-red peak intensity ratio (V/R) effectively approaching infinity, as the red emission peak is virtually absent. While asymmetric \ion{Ca}{ii} profiles with V/R~$<1$ are often attributed to stellar winds or mass motions in `hybrid' giants \citep[e.g.][]{Reimers1982, Smith2004}, a fully suppressed red peak is highly unusual.

\begin{figure}
        \centering
        \includegraphics[width=9cm]{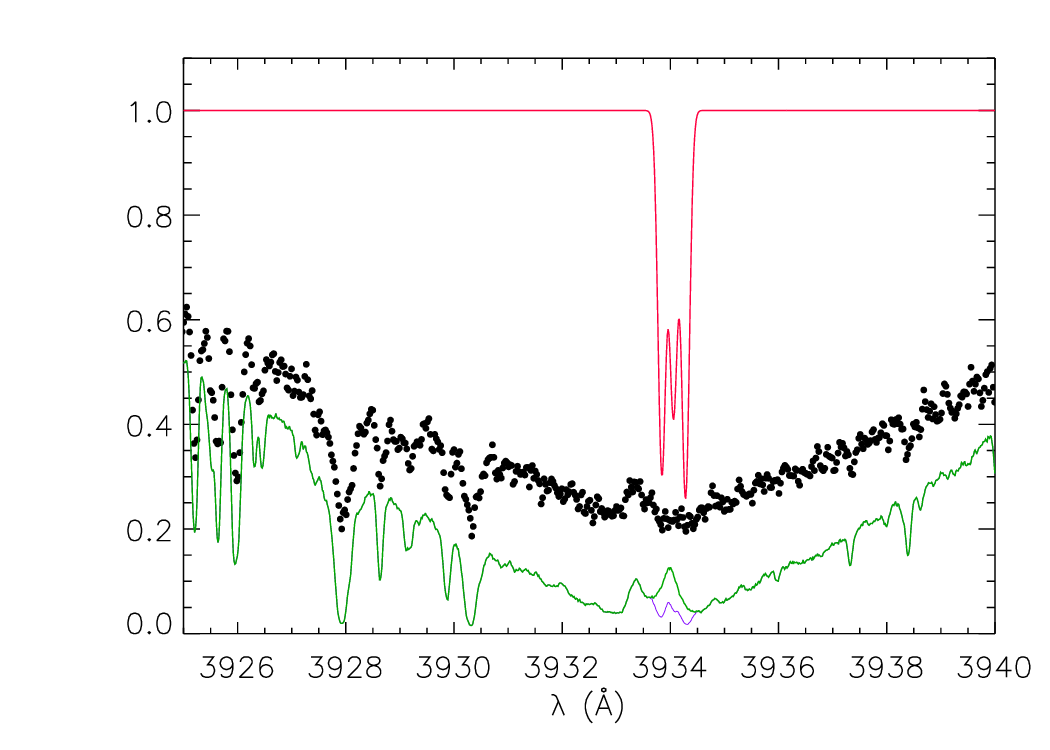}
        \caption{UVES spectrum of MG\,591 in the region of the \ion{Ca}{ii}\,K line (black dots shifted upwards by 0.2) along with the simulated IS absorption components (red line). The UVES spectrum of Arcturus is overlaid with a green line, while the purple line shows the effect of IS absorption.}
           \label{Fig:CaII_simul}%
    \end{figure}

We tested whether this extreme asymmetry results from IS absorption \citep[see e.g.][]{PacePasquini2004} using a high-resolution (R = 65\,000) UVES spectrum of Arcturus (taken on 2003-02-17) as a template. Multiplying the Arcturus spectrum (green line in Fig.~\ref{Fig:CaII_simul}) by the synthetic IS absorption profile from our \ion{Na}{i}-line analysis, we reproduced the observed MG\,591 profile (purple line in Fig.~\ref{Fig:CaII_simul}). This simulation demonstrates that the apparent absence of the red emission peak is an artefact of IS absorption rather than an intrinsic atmospheric property. Therefore, before further analysis, we corrected the observed spectra of our targets in the \ion{Ca}{ii} H and K region for the IS absorption components evaluated from the \ion{Na}{i} D lines.

\subsection{Magnetic activity}\label{sec:chrom}

\begin{figure}
\begin{center}
\includegraphics[width=9.2cm]{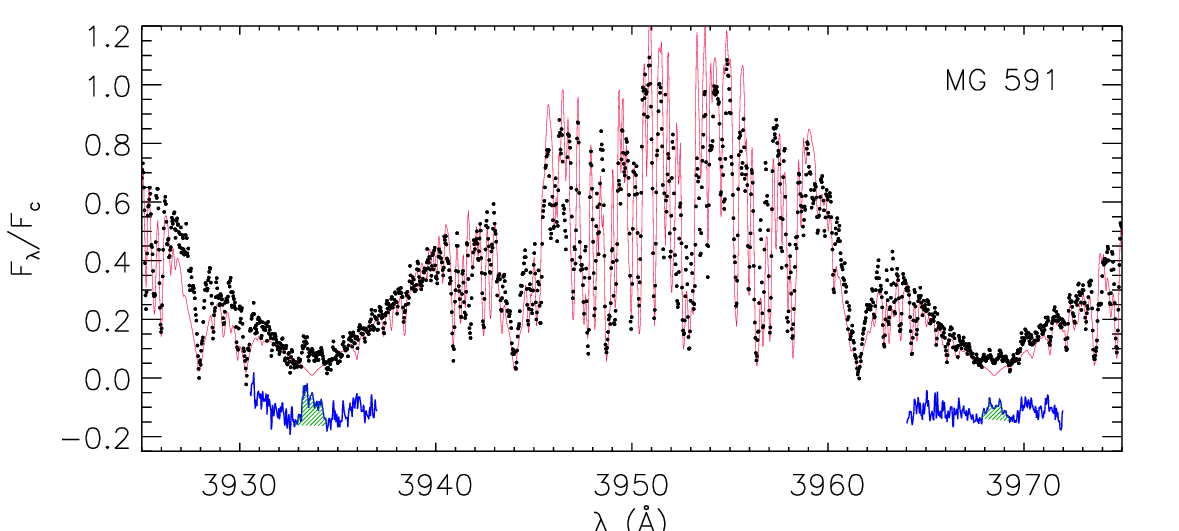}       
\includegraphics[width=9.2cm]{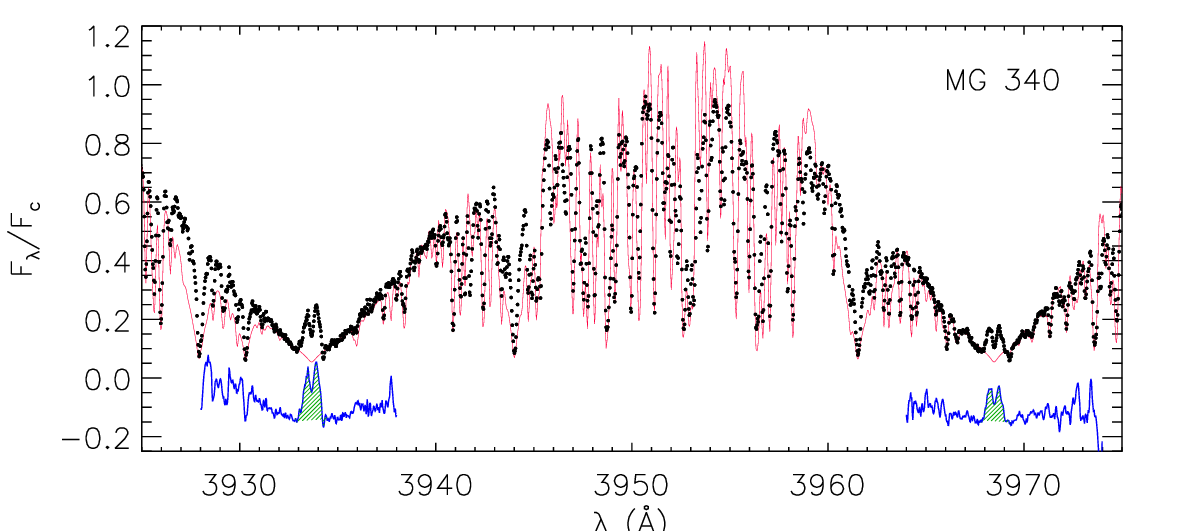}       
\vspace{0cm}
\caption{UVES spectra of two targets in the \ion{Ca}{ii} H and K region, corrected for IS absorption. In each panel, the observed spectra (black dots) are overlaid with the corresponding non-active templates (red lines). The residuals (observed minus template) are shown at the bottom of each panel with blue lines (shifted by $-$0.15 units for clarity). The chromospheric core emission, integrated to derive the equivalent widths $W_{\rm CaII-H}$ and $W_{\rm CaII-K}$, is highlighted by the hatched green areas.}
\label{fig:subtraction_CaII}
\end{center}
\end{figure}

The most sensitive diagnostics of chromospheric activity in the wavelength range of our data are the \ion{Ca}{ii} H and K lines. To measure chromospheric emission in the cores of these lines, we first corrected for IS absorption (Sect.~\ref{sec:ism}) and subsequently subtracted the photospheric contribution. Photospheric templates were generated using synthetic BT-Settl spectra \citep{Allard2012} with atmospheric parameters closest to those of our targets. These model spectra were degraded to the UVES resolution by convolution with a Gaussian profile of the appropriate width (FWHM~$=\lambda_{HK}/R$) and precisely aligned in wavelength with the target spectra. For each target, the difference between the observed and template spectra yields emission excesses in the cores of the H and K lines (Fig.~\ref{fig:subtraction_CaII}). These excesses were integrated to obtain the equivalent widths $W_{\rm CaII-H}$ and $W_{\rm CaII-K}$.

More effective indicators of chromospheric activity are the surface flux in each chromospheric line and the ratio of the line-to-bolometric luminosity, $R'$. For the \ion{Ca}{ii} H and K lines, these are defined as
\begin{equation}
F_{\rm CaII-K}  =  F_{3933}W_{\rm CaII-K}, 
\end{equation}
\begin{equation}
F_{\rm CaII-H}  =  F_{3968}W_{\rm CaII-H}, 
\end{equation}
\begin{equation}
R'_{HK}  =  (L_{\rm CaII-K}+L_{\rm CaII-H})/L_{\rm bol} = (F_{\rm CaII-K}+F_{\rm CaII-H})/(\sigma T_{\rm eff}^4),
\end{equation}

\noindent where $F_{3933}$ and $F_{3968}$ are the continuum fluxes per unit stellar surface area at the centre of the \ion{Ca}{ii} K and H lines, respectively. These continuum flux values are evaluated from the BT-Settl spectra \citep{Allard2012} at the specific \teff\ and \logg\ of the target. The uncertainties in the resulting surface fluxes were estimated by propagating the error in $W_{\rm CaII-K}$ (or $W_{\rm CaII-H}$)  and the uncertainty in the continuum flux ($F_{3933}$ or $F_{3968}$); the latter was determined by considering the errors of \teff\  and \logg. The equivalent widths, surface fluxes, and luminosity ratios measured for the four giants are reported in Table~\ref{Tab:CaII}. The values indicate low to moderate activity, in very good agreement with the range seen in the sample analysed by \citet{Pasquini2000}. Neglecting the IS absorption correction would underestimate the equivalent widths and surface fluxes by approximately 30--50\%.

\begin{table*}
\caption{\ion{Ca}{ii} H and K equivalent widths, fluxes, and luminosity ratio.}
\begin{center}
\begin{tabular}{lrrrrcccccc}
\hline
\hline
\noalign{\smallskip}
ID     & $W_{\rm CaII-K}$    &	err & $W_{\rm CaII-H}$	 &   err & $F_{\rm CaII-K}$ & err  & $F_{\rm CaII-H}$ & err & $\log R'_{HK}$  & err \\ 
       & \multicolumn{2}{c}{(\AA)} & \multicolumn{2}{c}{(\AA)} & \multicolumn{2}{c}{(erg\,cm$^{-2}$s$^{-1}$)} & \multicolumn{2}{c}{(erg\,cm$^{-2}$s$^{-1}$)}  \\  
\hline
\noalign{\smallskip}
 MG\,292 & 0.094 & 0.054 & 0.057 & 0.061 & 6.47e+04 & 3.73e+04 & 3.93e+04 & 4.19e+04 &  -5.37  & 0.25 \\ 
 MG\,340 & 0.209 & 0.082 & 0.120 & 0.092 & 2.67e+05 & 1.10e+05 & 1.53e+05 & 1.18e+05 &  -4.85  & 0.19 \\ 
 MG\,399 & 0.078 & 0.069 & 0.049 & 0.066 & 7.80e+04 & 7.12e+04 & 4.94e+04 & 6.70e+04 &  -5.34  & 0.32 \\ 
 MG\,591 & 0.127 & 0.088 & 0.090 & 0.076 & 8.84e+04 & 6.20e+04 & 6.31e+04 & 5.33e+04 &  -5.20  & 0.25 \\ 
\hline
\end{tabular}
\end{center}
\label{Tab:CaII}
\end{table*}

\begin{figure*}[t]
    \centering
    \includegraphics[width=8cm]{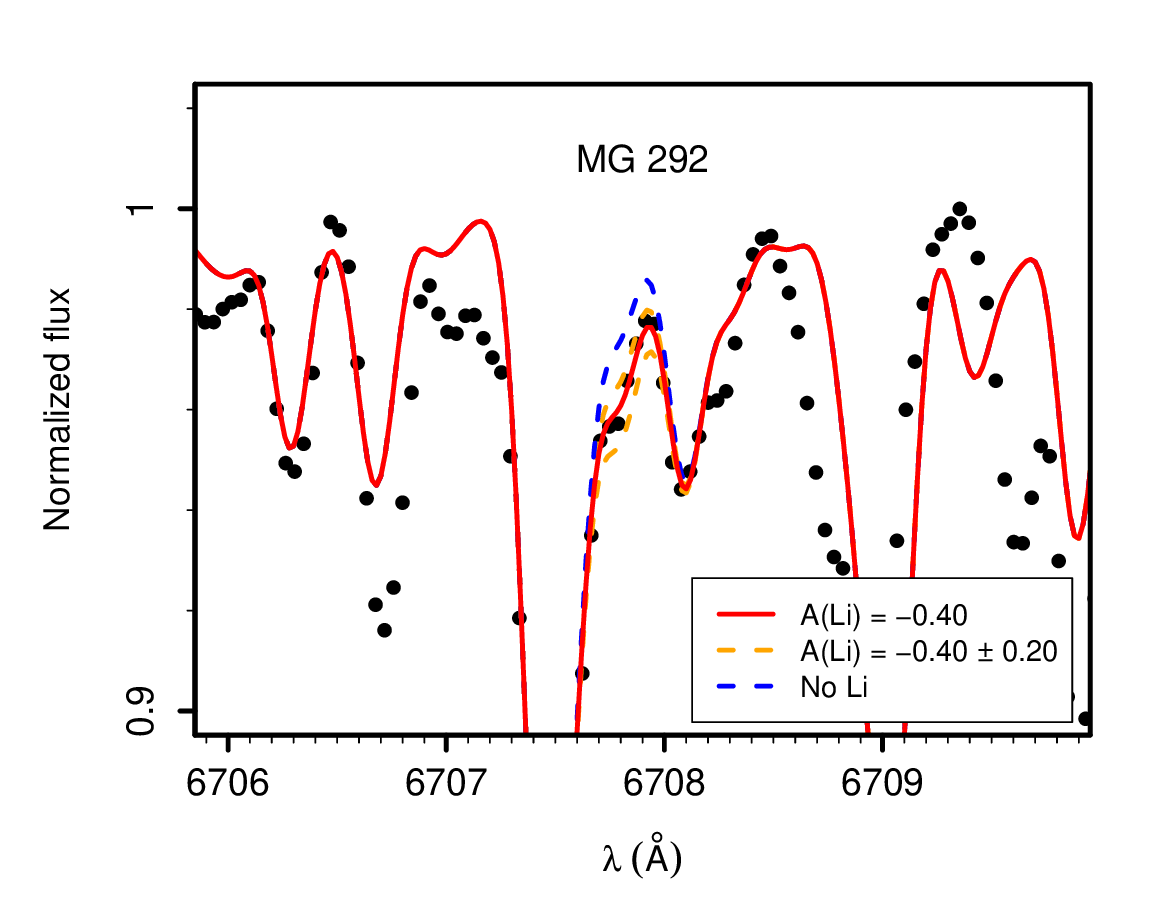}
    \includegraphics[width=8cm]{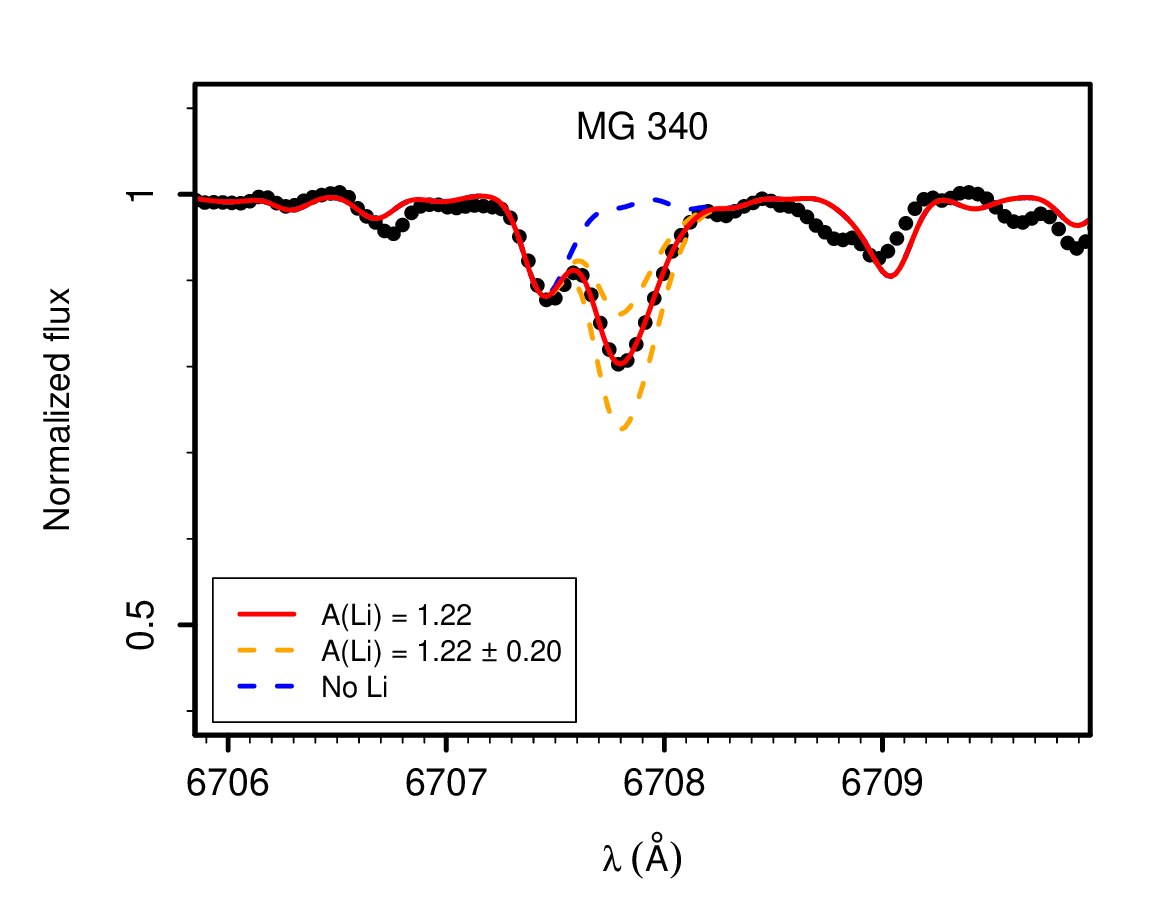}
    \includegraphics[width=8cm]{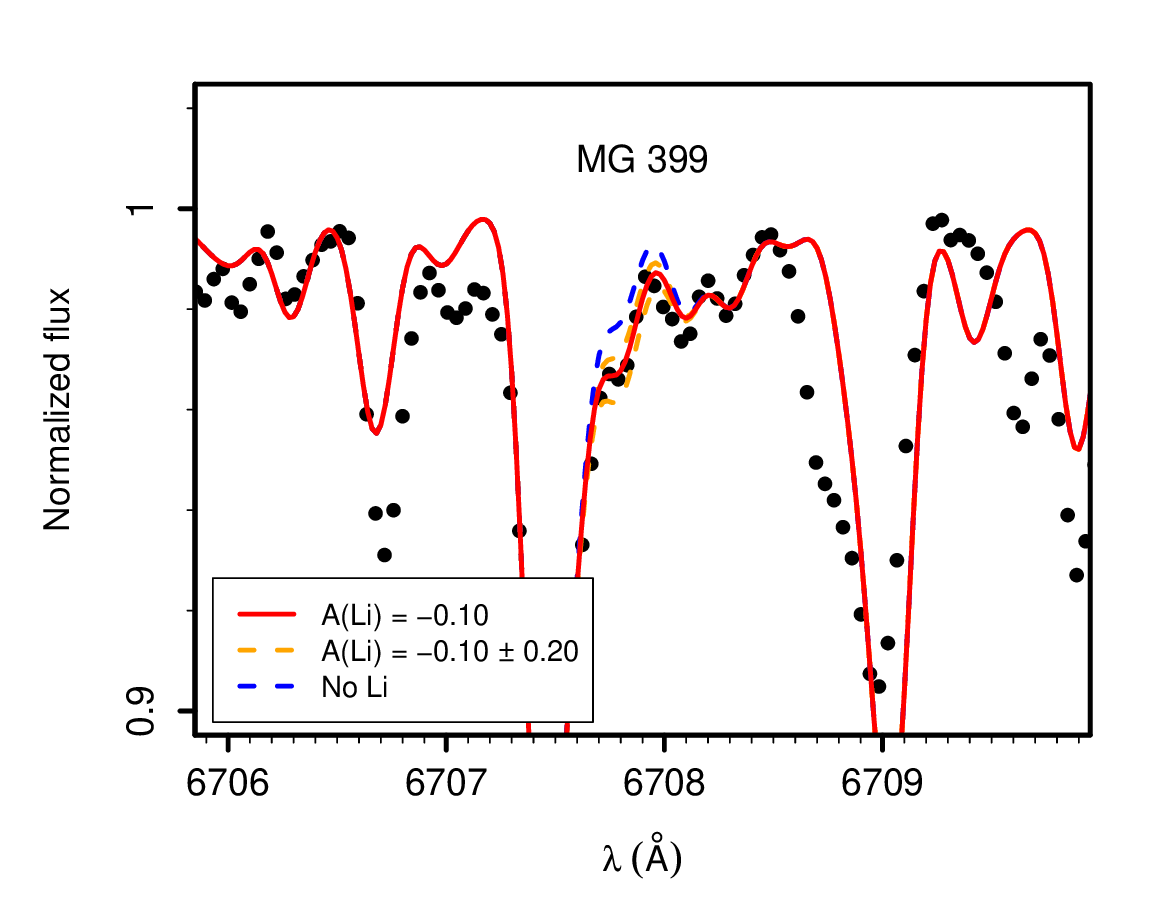}
    \includegraphics[width=8cm]{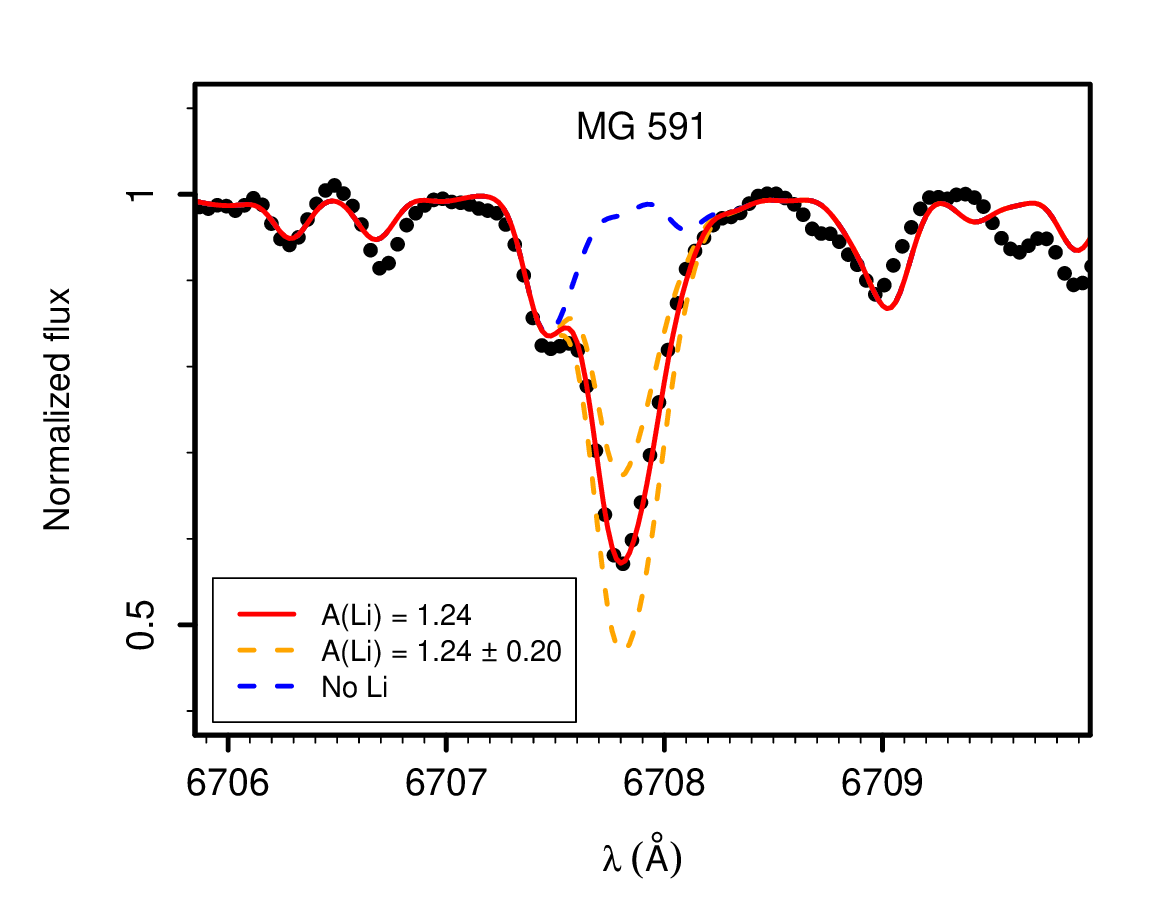}
    \caption{Fit of the Li line in MG 292 (top left), MG 340 (top right), MG 399 (bottom left), and MG 591 (bottom right). The observed spectra are shown as dots. The best fit is shown in red, the effect of changing the best fit abundance by $\pm$0.20 dex is shown in orange, and spectra computed without Li in blue.}
    \label{fig:li_fit}
\end{figure*}

\subsection{Lithium abundances}\label{sec:ali}

Lithium abundances were derived via spectrum synthesis with the \textsc{Turbospectrum} code \citep{turbospectrum}, adopting MARCS~1D model atmospheres. The transition probabilities ($\log{gf}$) of the two resonance fine-structure components of the \ion{Li}{i} line at 6708~\AA\ were taken from \citet{Yan1998}, and the isotopic splitting from \citet{Sansonetti1995}. The hyperfine structure of the lines was adopted from \citet{Hobbs1999}. The solar isotopic ratio was assumed, $^6$Li:$^7$Li = 7.589:92.411 \citep{Lodders2021}. For the \ion{Fe}{i} and \ion{V}{i} features that blend with the Li line, we used the astrophysically calibrated $\log{gf}$ values from the \textit{Gaia}-ESO line list \citep{Heiter2021}. For the CN molecule, which also contributes blending lines in this wavelength region, we adopted the data from \citet{Brooke2014}. Examples of the fit are shown in Fig.~\ref{fig:li_fit}. The abundances are listed in Table~\ref{tab:LiCNO}.

For the two comparison stars, MG\,292 and MG\,399, we only report the upper limits. The abundances derived for MG\,340 and MG\,591 are A(Li) = 1.25  $\pm$ 0.03 and 1.24  $\pm$ 0.03, respectively, very close to the values reported by \emph{Gaia}-ESO; A(Li) = 1.28 $\pm$ 0.04 and A(Li) = 1.20 $\pm$ 0.06, respectively. We computed abundance corrections based on the sophisticated modelling of the Li line performed using three-dimensional (3D) model atmospheres and taking into account the departure from the local thermodynamic equilibrium (non-LTE) of \citet{Wang2021}. The corrections are negligible, $-$0.01 and +0.02 for MG\,340 and MG\,591, respectively. We therefore ignored the corrections in the following discussion and directly used the Li abundances derived in this work.

\begingroup
\renewcommand{\arraystretch}{1.2}

\begin{table*}[ht]
    \centering
    \caption{Carbon isotopic ratios and abundances derived in this work for Li, C, and N, including the number of features used in the case of the C and N abundances.}
    \begin{tabular}{crccccccc}
        \hline\hline
        ID    &  A(Li) & [C/Fe]              & n\_[C/Fe] & [N/Fe]        &  n\_[N/Fe]     & [C/N] & C/N &$^{12}$C/$^{13}$C \\ \hline
        MG\,292 & $\leq$ $-$0.40 & $-0.25 \pm 0.01$   &    2     &$0.31\pm0.03$   &   10    & $-$0.56  & 1.12& 19$^{+2}_{-1}$ \\ 
        MG\,340 &  $1.25 \pm 0.03$ & $-0.23 \pm 0.01$   &    2     &$0.19 \pm 0.03$ &   8    & $-$0.42 & 1.55& 28$^{+10}_{-4}$ \\ 
        MG\,399 & $\leq$ $-$0.10 & $-0.25$            &    1     &$0.23\pm 0.03$  &   9     & $-$0.48 & 1.35& 20$^{+3}_{-1}$ \\ 
        MG\,591 & $1.24 \pm 0.03$  & $-0.22 \pm 0.03$   &    2     &$0.32 \pm 0.04$ &   9     & $-$0.54 & 1.17& 28$^{+4}_{-2}$ \\ \hline
    \end{tabular}
    \tablefoot{For all stars we adopted [O/Fe] = 0 (see text). }
    \label{tab:LiCNO}
\end{table*}

\endgroup

\subsection{Carbon, nitrogen, oxygen, and $^{12}$C/$^{13}$C}\label{sec:cno}

The methodology and procedure follow those used in the \emph{Gaia}-ESO survey \citep[see][]{grazina2015}. In short, we used the \textsc{Turbospectrum} code to synthesise the spectra and determined the abundances by inspecting each line separately to ensure the best fit. We used the \emph{Gaia}-ESO linelist \citep{Heiter2021} and an iterative method to determine CNO abundances, since these elements are bound by molecular equilibrium, in particular through the CO molecule. Therefore, the oxygen abundance is usually determined first and then fixed and used to constrain C and N, iterating both until consistency.

In both our new data and the spectra obtained by the \emph{Gaia}-ESO survey, a telluric line contaminates the forbidden oxygen [O I] line at 6300.3 \AA. This spectral line is essentially immune to 3D and non-LTE effects, making it the best oxygen abundance indicator for our type of stars \citep{Amarsi2019}. Looking for alternative abundance indicators, we searched for the [O I] 6363 \AA~line but found it to be barely detectable and within a region of continuum depression (a wide Ca auto-ionisation line); as a result, we could not determine oxygen abundance from any of the forbidden lines. We performed instead spectral synthesis of the \ion{O}{i} triplet lines at 7772-7775 \AA~using \textsc{TurbospectrumNLTE} \citep{Gerber2023}, which makes use of the model atom for oxygen from \citet{Bergemann2021}. We could fit the lines and found a mean [O/Fe] = +0.40 $\pm$ 0.15 in non-LTE. This value seems too high for a close to solar metallicity open cluster and the line-by-line scatter is considerable. Investigating the recent literature, we found that \citet{Otto2026} reports [O/Fe] = $-$0.06 for Trumpler 20 using infrared spectra from the Milky Way Mapper survey. In this case, the oxygen abundances are derived from OH molecular lines in the $H$ band without taking into account 3D or non-LTE corrections. Given the discrepancy with our oxygen triplet determination and the associated methodological uncertainties, we believe that assuming instead [O/Fe] = 0.0 dex for the cluster is the most reasonable solution until data where the [\ion{O}{I}] lines can be used become available. This solution agrees well with expectations from models of Galactic evolution \citep{Kobayashi2020} and with the level and variance of [O/Fe] observed in thin disc stars \citep[e.g.][and references therein]{BertrandeLis2016, Franchini2021}, given that the cluster's metallicity is close to solar. The abundance of carbon was determined using the Swan C$_{2}$ bands at 5135 and 5635~\AA~(see an example in Fig.~\ref{fig:c2_591}), while the abundance of nitrogen was obtained from two distinct CN regions near 6478 and 8000~\AA.

The best indicator of the $^{12}$C/$^{13}$C ratio is the band at 8004.7~\AA, which was used in this work. The results are provided in Table~\ref{tab:LiCNO}. Note that the errors in $^{12}$C/$^{13}$C are asymmetric, because the feature grows rapidly with decreasing $^{12}$C/$^{13}$C ratio, becoming easier to detect. Figures~\ref{fig:13c_292_591} and \ref{fig:13c_340_399} show comparisons between the stellar spectra in the region of $^{12}$CN and $^{13}$CN lines between 8002--8006~\AA. The comparisons demonstrate the differences and similarities between the C/N and $^{12}$C/$^{13}$C ratios.

\subsection{Spectral energy distribution and infrared excess}\label{sec:sed}

To search for infrared (IR) excesses in our sample, a possible sign of mass loss or accretion, we built their spectral energy distributions (SEDs) using VOSA \citep[Virtual Observatory SED Analyzer,][]{Bayo2008} and fitted the SEDs using ATLAS9 models \citep{CadtelliKurucz2003}. We used a combination of photometric data from different sources, including (when available): $u$, $g$, $r$, $i$, and H$\alpha$ bands from VPHAS+ \citep[VST Photometric H$\alpha$ Survey of the Southern Galactic Plane and Bulge,][]{Drew2014}; Johnson $B$ and $V$ bands from APASS \citep[AAVSO Photometric All Sky Survey,][]{APASS}; \emph{Gaia} DR3 $G$, $BP$, $RP$, and $G_{\rm RVS}$ bands \citep{Riello2021, Sartoretti2023}; synthetic photometry based on \emph{Gaia} low-resolution spectra in the Johnson $B$, $V$, $R$, and $I$, Hubble Space Telescope ACS $F606W$ and $F814W$, Pan-Starrs $y$, and Sloan $g$, $r$, $i$, and $z$ bands \citep{GaiaSynthetic}; $J$, $H$, and $K_s$ bands from 2MASS \citep[Two Micron All Sky Survey,][]{survey-2MASS}; and $W1$, $W2$, $W3$, and $W4$ bands from WISE \citep[Wide-field Infrared Survey Explorer,][]{Wright2010}. For the SED fitting, we used the differential reddening determined in \citet{Donati2014} and the distances based on \emph{Gaia} EDR3 parallaxes.

The resulting SEDs and fits are shown in Fig. \ref{fig:sed}. Star MG 292 (Li depleted) shows a clear excess in all four WISE bands (redwards from 3.4 $\mu$m). The star MG\,399 (Li depleted) shows excess in $W3$ and $W4$ (12 and 22 $\mu$m, respectively). For the Li-richer stars, MG 591 has a small excess in $W4$ while MG 340 shows no IR excess (but its $W4$ magnitude is only an upper limit). We recall that the WISE point spread function (PSF) is between 6-7.4 arcsec for $W1$, $W2$, and $W3$, reaching $\sim$ 12 arcsec for $W4$. This means that the measured magnitudes can be affected by some blending of sources. Inspection of 2MASS images shows that within 7 arcsec all stars should be relatively free of bright contamination. Within 12 arcsec, only MG 399 seems to be affected by a nearby star of a similar brightness. 

\section{Discussion}
\label{sec:discussion}

\begin{table*}[ht]
    \centering
    \caption{Model predictions for the carbon isotopic ratios and abundances of Li, C, and N in different evolutionary stages.}
    \small{
    \begin{tabular}{ccccccccc}
        \hline\hline
        Model  & Stage & Mass ($M_{\odot}$)  &  A(Li) & [C/Fe] & [N/Fe] &  [C/N] & C/N &  $^{12}$C/$^{13}$C \\ 
        \hline
        PARSEC (std) & RGB (4750 K) & 1.786 & -- & $-$0.18 & +0.40 & $-$0.58 & 1.14 & -- \\
        PARSEC (rot) & RGB (4750 K) & 1.790 & -- & $-$0.18 & +0.41 & $-$0.59 & 1.11 & -- \\
        L12 (std) & RGB (4750 K) & 1.50 & 1.51 & $-$0.12 & +0.30 & $-$0.43 & 1.51 & 23 \\
        L12 (ext) & RGB (4750 K) & 1.50 & 0.50 & $-$0.14 & +0.35 & $-$0.49 & 1.30 & 21 \\
        L12 (std) & RGB (4750 K) & 2.00 & 1.43 & $-$0.16 & +0.35 & $-$0.51 & 1.25 & 22 \\
        L12 (ext) & RGB (4750 K) & 2.00 & 0.60 & $-$0.19 & +0.39 & $-$0.58 & 1.06 & 19 \\
        PARSEC (std) & RC & 1.81 to 1.85 & -- & $-$0.18 & +0.42 & $-$0.60 & 1.09 & -- \\
        PARSEC (rot) & RC & 1.81 to 1.85 & -- & $-$0.18 & +0.42 & $-$0.60 & 1.09 & -- \\
        L12 (std) & RC & 1.50 & 1.45 & $-$0.15 & +0.35 & $-$0.50 & 1.29 & 23 \\
        L12 (ext) & RC & 1.50 & $-$0.78 to $-$0.28 & $-$0.19 & +0.41 & $-$0.60 & 1.02 & 12 \\
        L12 (std) & RC & 2.00 & 1.39 & $-$0.20 & +0.41 & $-$0.61 & 0.99 & 22 \\
        L12 (ext) & RC & 2.00 & 0.24 to 0.34 & $-$0.23 & +0.49 & $-$0.72 & 0.76 & 16 \\
         \hline
    \end{tabular}
    \tablefoot{In the first column, L12 refers to the evolutionary tracks of \citet{Lagarde2012models} with standard physics (std) or with extra mixing (ext). The initial Li abundance in this case is the meteoritic value, A(Li) = 3.26. For PARSEC, values are given for isochrones in the case computed without rotation (std) and for a case computed with initial rotation of 30\% the critical velocity (rot).}
    }
    \label{tab:models}
\end{table*}

We now compare the observed abundances with the model predictions to assess the evolutionary stage of our sample stars. Figures~\ref{fig:ali}, \ref{fig:cn}, and \ref{fig:c1213} compare Li, C/N, and $^{12}$C/$^{13}$C measurements to the models of \citet{Lagarde2012models} computed with standard physics (i.e. convection only) and with extra mixing (rotation induced mixing, with initial velocity in the zero age main sequence of 30\% the critical velocity, and thermohaline mixing). The model values for two evolutionary stages are listed in Table~\ref{tab:models}: i) at $T_{\rm eff}$ $\sim$ 4750~K (close to the value of MG\,340 and MG\,399), in the lower part of the RGB; and ii) in the RC. The Table also lists C and N abundances from the same PARSEC isochrone used in Figure~\ref{fig:kiel}, at the same two evolutionary stages.

Based on the 1.66 Gyr and [Fe/H] = +0.17 isochrone from \citet{parsecrot, Nguyen2025}, the main-sequence turn-off stars in Trumpler\,20 have an initial mass of 1.55~M$_{\odot}$ (model computed without rotation) or 1.51~M$_{\odot}$ (model with initial rotation of 30\% the critical velocity). From the bottom to the tip of the RGB, the initial stellar mass ranges from 1.78 to 1.81~M$_{\odot}$, in the case without rotation, or from 1.79 to 1.81 M$_{\odot}$, in the case computed with rotation. In the RC, there should be stars with an initial mass interval between 1.81 and 1.85~M$_{\odot}$ (without rotation) or between 1.81 and 1.85~M$_{\odot}$ (with rotation). Thus, Trumpler\,20 giants should have initial masses between 1.78 and 1.85~M$_{\odot}$, with the lower mass stars at the base of the RGB and the higher mass stars located at the RC. These values assume no mass loss. In the following, we discuss the stellar pairs separately, as they appear to be in different evolutionary stages.

\subsection{The brighter giants MG\,292 and MG\,591}\label{sec:292591}

\begin{figure}
        \centering
        \includegraphics[width=9cm]{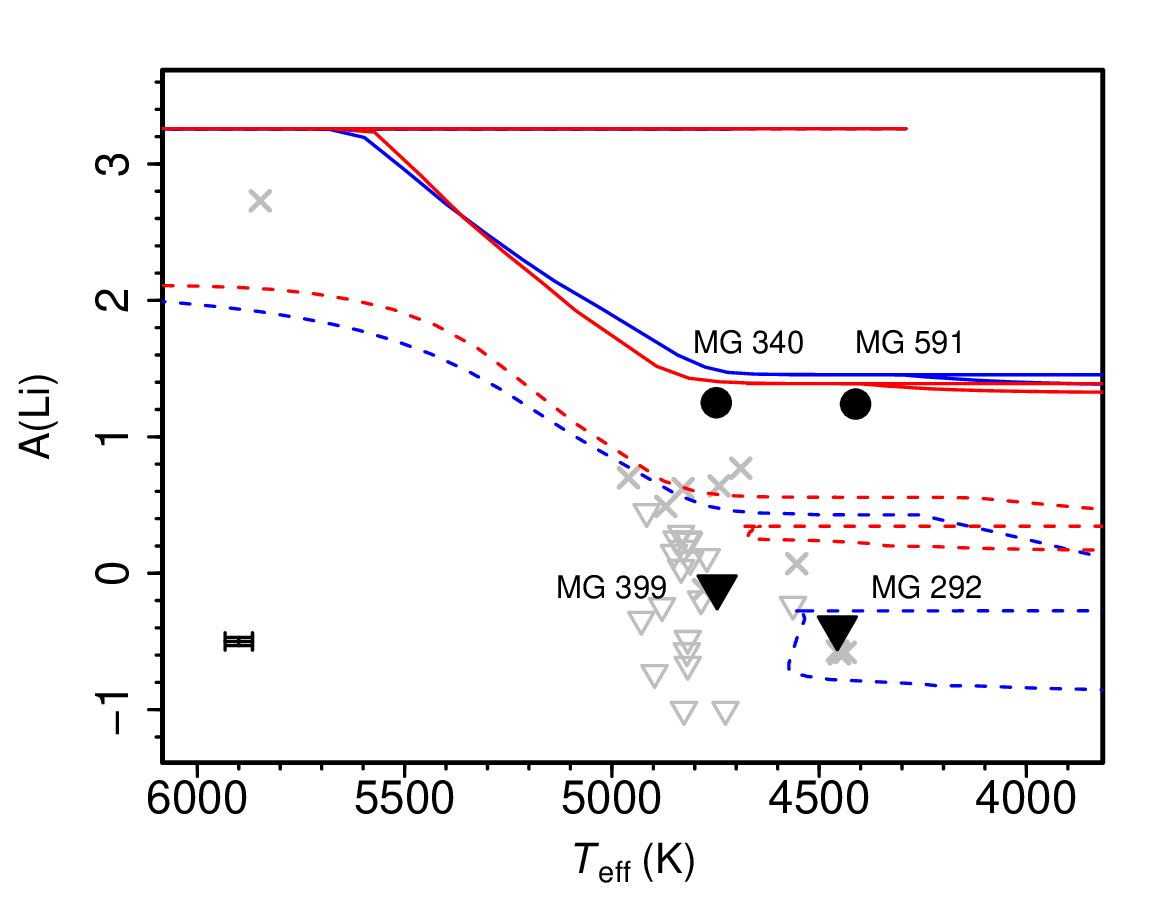}
        \caption{Lithium abundance as a function of $T_{\rm eff}$. Symbols are mostly as in Fig.~\ref{fig:kiel} except that those giants with upper limits are now shown as upside down triangles. For the four named stars, we show the Li abundances derived here. For the remaining stars, the \textit{Gaia}-ESO values are shown. Lines are model predictions from \citet{Lagarde2012models} for standard models (solid) and including rotation-induced mixing and thermohaline mixing (dashed). In blue and red are models for stars of 1.5 M$_{\odot}$ and 2.0~M$_{\odot}$, respectively, all for solar metallicity. On the bottom left is a typical error bar with the \textit{Gaia}-ESO value for $T_{\rm eff}$ ($\pm$33~K, but note that for MG\,591 and MG\,340 the error we achieved is half of that) and $\pm$0.03~dex for A(Li).}
        \label{fig:ali}
    \end{figure}

\begin{figure}
        \centering
        \includegraphics[width=9cm]{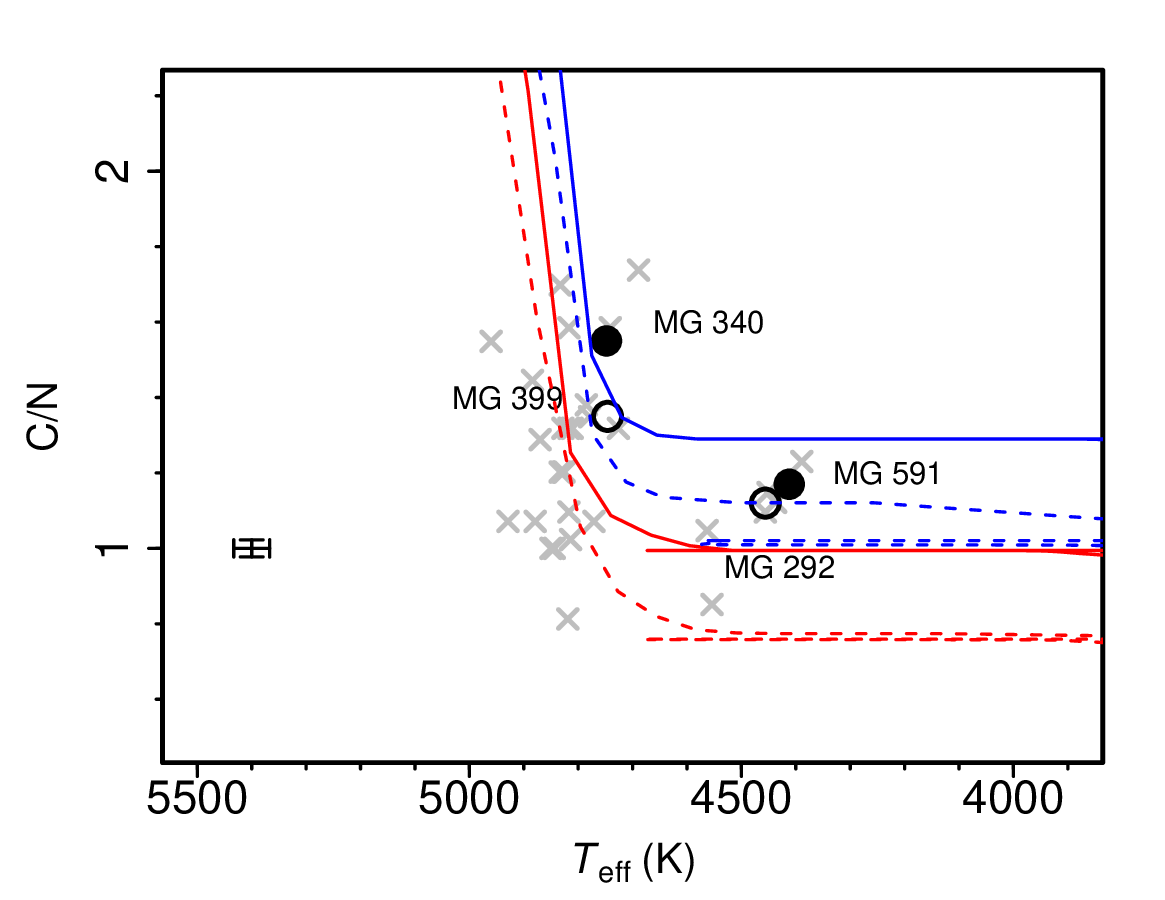}
        \caption{C/N ratio as a function of $T_{\rm eff}$. Symbols are as in Fig.~\ref{fig:kiel} and lines are as in Fig.~\ref{fig:ali}. On the bottom left is a typical error bar ($\pm$33~K for $T_{\rm eff}$ from \textit{Gaia}-ESO and $\pm$0.02~dex for C/N from our analysis).}
        \label{fig:cn}
    \end{figure}

\begin{figure}
        \centering
        \includegraphics[width=9cm]{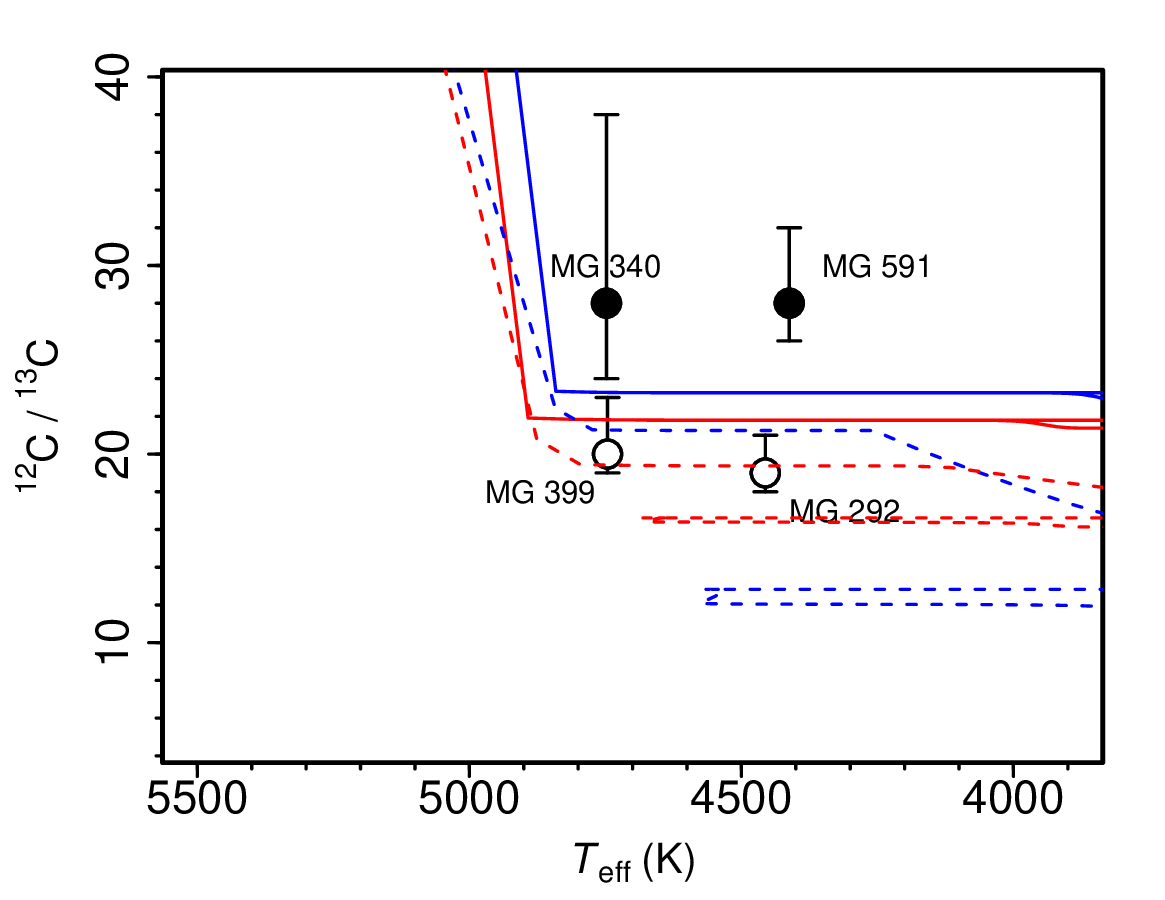}
        \caption{$^{12}$C/$^{13}$C ratio as a function of $T_{\rm eff}$ for the four giants analysed in this work. Symbols and lines are as in the previous Fig.~\ref{fig:cn}. Error bars in $T_{\rm eff}$ are of the order of the symbol sizes.}
        \label{fig:c1213}
    \end{figure}

We first examine the brighter giants, MG\,292 and MG\,591, which seem to be at the luminosity bump (Fig.~\ref{fig:kiel}). Our analysis confirms their difference in Li abundance, with MG\,591 having a value close to the expectations of standard models and MG\,292 being strongly Li-depleted (Fig.~\ref{fig:ali}). The C/N ratio of the two stars is essentially the same (Fig.~\ref{fig:cn}). Their C/N ratio and their position in the Kiel diagram show that both stars have completed the first dredge-up. Most interestingly, we now find that the two stars have different values of their carbon isotopic ratios (Fig.~\ref{fig:c1213}), confirming that, despite their similar atmospheric parameters, they have suffered distinct mixing histories.

To guide the interpretation of the comparison with the theoretical models, we note that in Figs.~\ref{fig:ali} and \ref{fig:c1213} the evolutionary tracks including extra mixing for stars of 1.5 and 2.0~M$_{\odot}$ exhibit markedly different behaviour. This discrepancy arises from the fact that a 2.0~M$_{\odot}$ red giant is an intermediate-mass star. Such stars do not have a luminosity bump in their RGB ascent. Intermediate-mass stars ignite helium quiescently in the core before reaching that evolutionary phase, and therefore will not undergo thermohaline mixing. In contrast, a 1.5~M$_{\odot}$ red giant is a low-mass star. It experiences extra mixing at the luminosity bump and subsequently undergoes the He flash at the tip of the RGB. This additional mixing after the bump is the reason why the model for a 1.5~M$_{\odot}$ red giant shows a further decrease in Li and $^{12}$C/$^{13}$C starting at about 4200~K, with the curves looping back at low values when the star is at the RC. 

Taking into account the above, the $^{12}$C/$^{13}$C ratio of MG\,292 indicates that this star has not been affected by thermohaline mixing at the luminosity bump. Moreover, the measured carbon isotopic ratio does not unambiguously discriminate whether the star is presently evolving as a low- or intermediate-mass star (i.e. whether the carbon isotopic ratio will still decrease as the star ascends the RGB). At the same time, the star seems to exhibit signatures of rotation-induced mixing in the Li abundance. However, the inferred magnitudes of the effects are not fully consistent across the Li abundance, C/N ratio, and $^{12}$C/$^{13}$C isotopic ratio diagnostics. In particular, the C/N ratio of MG\,292 in Fig.~\ref{fig:cn} seems closer to where the standard (non-rotating) model prediction of a 1.8 M$_{\odot}$ star would be located (which would be in between the two solid lines). However, its measured $^{12}$C/$^{13}$C ratio is closer to where the model with rotation-induced extra mixing is expected to be. Given the uncertainties, the set of measurements would still be marginally compatible with an evolutionary track for a $\sim$1.8~M$_{\odot}$ star lying between the 1.5 and 2.0~M$_{\odot}$ model sequences in both Figs.~\ref{fig:cn} and \ref{fig:c1213}. However, reproducing the observed Li abundance clearly requires either more efficient Li depletion than currently assumed or a lower initial main-sequence Li abundance than that adopted in the models.

The case of the star MG\,591 is more difficult to interpret in light of the available models. The abundance pattern shows that the star has not undergone any extra mixing, whether thermohaline or rotation-induced. Its Li abundance is very close to the predictions of the standard models (Fig.~\ref{fig:ali}). Its C/N ratio (Fig.~\ref{fig:cn}) lies between the values predicted by the 1.5 and 2.0~M$_{\odot}$ standard models, which is, in principle, consistent with expectations for a star of 1.8~M$_{\odot}$. However, the star exhibits a high $^{12}$C/$^{13}$C ratio that is in clear disagreement with model predictions (Fig.~\ref{fig:c1213}). This value is entirely incompatible with the expectations for a giant after the first dredge-up. To emphasise the discrepancy with MG\,292, Fig.~\ref{fig:13c_292_591} shows a direct comparison of the molecular characteristics $^{12}$CN and $^{13}$CN in the two stars. 

During the first dredge-up, the deepening convective layer reaches the $^{13}$C pocket before the $^{14}$N-rich region \citep[see e.g. Fig.~2 in][]{CharbonnelLagarde2010}. Therefore, it is very hard to explain star MG\,591, which seems to have dredged-up as much $^{14}$N as predicted by the models, but less $^{13}$C. Moreover, there is one more important inconsistency in the whole comparison between MG\,292 and MG\,591. We find that the two stars have similar C/N ratios (and their $^{12}$CN features are identical; see Fig.~\ref{fig:13c_292_591}). Nevertheless, to explain Li in MG\,292 we need strong rotation-induced mixing, while for MG\,591 we require the absence of such effects. According to the models, this difference should affect the C/N ratios. One could try to attribute this to uncertainties in the abundance determination, but a direct spectra comparison shows that their C/N is indeed the same. 

\citet{Smiljanic2016}, following the scenario proposed by \citet{CharbonnelZahn2007}, suggested that the inhibition of extra mixing in MG\,591 (and MG\,340, discussed in Sect.~\ref{sec:340399} below) could be associated with magnetic activity experienced during the main-sequence phase. This motivated our analysis of the Ca H and K lines to investigate possible remaining differences in chromospheric activity between giants with low and high Li abundances. In our analysis, however, we did not detect any differences between the stars. Indeed, none of the sample stars show evidence of ongoing strong chromospheric activity (Tab.~\ref{Tab:CaII}). 

The last property to be compared between the stars is the IR excess. We find that the Li-depleted giant MG\,292 shows a clear IR excess in all four WISE bands (Fig. \ref{fig:sed}). This indicates a large amount of dust relatively close to the star, suggesting a history of mass loss or mass accretion. Usually, engulfment of planets is considered as a channel capable of explaining enhanced Li abundances on the surface of a star \citep[e.g.][and references therein]{AguileraGomez2016,AguileraGomez2020}. However, depending on the stellar mass and the size of its surface convective layer, this signature can be short lived \citep{Sevilla2022}. This is because accretion of metal-rich material triggers the onset of thermohaline mixing \citep{TheadoVauclair2012} which, after some time, may result in a strongly Li-depleted star \citep{Sevilla2022}. This could be a plausible explanation for MG\,292, given the observed discrepancy between its strong Li depletion and the more moderate mixing suggested by C/N and $^{12}$C/$^{13}$C, as discussed above. 

\subsection{The less luminous giants MG\,340 and MG\,399}\label{sec:340399}

Turning to the less luminous giants, our analysis once more confirms that their A(Li) values differ. Star MG\,340 exhibits a Li abundance consistent with the predictions of standard models, whereas MG\,399 is heavily depleted in Li. The Li content of MG\,399 suggests that it has experienced stronger rotation-induced mixing than what is included in the models shown in Fig.~\ref{fig:ali}. 

Both MG\,340 and MG\,399 have higher C/N values than stars MG\,292 and MG\,591 (Fig.~\ref{fig:cn}). Their C/N values are different, as can be seen directly from a comparison of the spectra (Fig.~\ref{fig:13c_340_399}). Interestingly, the comparison with the models indicates that neither star has completed the first dredge-up (which is also true in a comparison with the values in the PARSEC models of Table~\ref{tab:models}). These giants are most likely in the early RGB and not in the RC phase. This discovery may give a completely different interpretation to the apparently extended RC seen in Fig.~\ref{fig:kiel}. It suggests that there is no extended clump in this cluster, just a simple mix of stars at the RC with stars still experiencing the first dredge-up. The distribution of C/N ratios from Gaia-ESO for other cluster giants, in principle, supports the interpretation that several of them are still experiencing the first dredge-up (Fig.~\ref{fig:cn}). However, the error bar affecting the Gaia-ESO C/N ratios is larger ($\pm$ 0.14 dex) and may be responsible for some of the observed scatter. A firm conclusion about the dual nature of the clump in this cluster requires first better C and N abundances and second the determination of carbon isotopic ratios in a larger sample of giants.

Regarding the $^{12}$C/$^{13}$C ratio (Fig.~\ref{fig:c1213}), we again find that the giant with detected Li (MG\,340 in this case) does not agree with the model prediction, even though in this instance the discrepancy is only marginal within the uncertainties. For this warmer star, the $^{13}$CN feature is weaker and harder to analyse (see Fig.~\ref{fig:13c_340_399}). In contrast, the $^{12}$C/$^{13}$C ratio measured for MG\,399 is low and matches the expected post–first-dredge-up value for a $\sim$1.8~M$_{\odot}$ star that has experienced rotation-induced mixing. As mentioned above, during the first dredge-up, the deepening convective envelope encounters the $^{13}$C-enriched layer before reaching the region enhanced in $^{14}$N \citep[see Fig.~2 in][]{CharbonnelLagarde2010}. This explains why, for MG\,399, the $^{12}$C/$^{13}$C ratio has already reached its post–first-dredge-up level while the C/N ratio has not yet done so (Figs.~\ref{fig:cn} and \ref{fig:c1213}). 

The values of the $\log(R'_{HK})$ activity indicator measured in the two stars are slightly different but still agree within the uncertainties (Table~\ref{Tab:CaII}). The first dredge-up is still on-going in these stars, and this is one of the evolutionary phases in which strong activity in giants is usually detected \citep{Auriere2015, Charbonnel2017}. The origin of magnetic fields in giants is not well understood. A dynamo process may explain why the majority of magnetic field detections are concentrated in stars during the first dredge-up or the core-He burning phases, when the convective layer is deep \citep{Charbonnel2017}. The possibility of buried fossil magnetic fields also exists, since about 50\% of giants with masses between 1.6-2.0~M$_{\odot}$ have magnetic fields in the core \citep{Stello2016}. Nevertheless, our stars do not show strong signs of activity. This observation can be seen as evidence that MG\,340 was not magnetically active during the main sequence, in disagreement with the scenario proposed in \citet{Smiljanic2016}. 

Moreover, the influence of present or past magnetic activity on the extra mixing processes remains somewhat unclear. A recent study of RS~Canum Venaticorum (RS~CVn) systems — close binary stars in which at least one component exhibits intense magnetic activity — by \citet{Bale2025} found that many objects show lithium abundances consistent with models that include thermohaline mixing. Their findings also suggest that the onset of additional mixing influencing both lithium and the carbon isotopic ratios may take place at an earlier evolutionary phase than is usually seen in ordinary red giant stars.

Similarly to what was observed for MG\,292, the Li value in MG\,399 indicates stronger effects of rotation-induced mixing than what is needed to explain C/N and $^{12}$C/$^{13}$C. The star MG\,399 also shows some IR excess (Fig.~\ref{fig:sed}) but not as marked as in MG\,292, with a detection possible only redwards from the mid-IR (the $W3$ band at 12~$\mu$m). Inspecting the 2MASS images, we found that for the PSF size of $W4$, but not of $W3$, the magnitude measured for MG 399 could be contaminated from a nearby source of a similar brightness. Together, $W3$ and $W4$ seem to indicate that some of the excess IR belongs to MG 399. This again suggests a previous accretion of planetary material, at an earlier evolutionary stage, followed by thermohaline mixing that causes a strong depletion of Li \citep[see][]{Sevilla2022}. 

\subsection{Alternative channels for Li enrichment}\label{sec:scenarios}

Lithium enrichment may be an alternative way to explain the elevated Li abundances in MG\,340 and MG\,591. About 2–5\% of giants are Li-rich, with abundances that can exceed the solar meteoritic value \citep[e.g.][and references therein]{Casey2016, DeepakReddy2019}, although the enrichment mechanism remains debated \citep[see e.g.][]{Denissenkov2024, Sayeed2024, delaReza2025}. Our stars do not meet the usual Li-rich criterion, A(Li) $>$ 1.50 \citep{Charbonnel2020}, but this threshold may need to be revised if enhanced Li depletion is the standard evolutionary outcome \citep[e.g.][]{Sun2022}.

Lithium-rich giants are mostly linked to the RC \citep{Kumar2011, Yan2021}, with Li enrichment tentatively associated with the He-core flash \citep{DeepakLambert2021, Mallick2023}. However, there are cases where the association to other evolutionary stages seems more likely \citep[e.g.][]{Tsantaki2023}. Notably, \citet{Magrini2021b} found that about 35\% of RC stars in six open clusters have Li abundances comparable to or higher than those of upper RGB stars. Nevertheless, if Li enrichment occurs during or after the He flash, \citet{Magrini2021b} and \citet{Chaname2022} showed that the process is not ubiquitous.

The $^{12}$C/$^{13}$C ratios of MG\,340 and MG\,591 (and C/N in MG\,340) strongly suggest that the stars are not in the RC. Even taking into account the large uncertainty in the $^{12}$C/$^{13}$C value of MG\,340, we see that the ratio is clearly different from the one seen in its comparison star, MG 399. In this case, it seems unlikely that we are seeing the effects of the same mechanism responsible for classical Li-rich giants. Moreover, the fact that we find MG\,340 to be a first ascent RGB star instead of an RC giant suggests that the findings of \citet{Magrini2021b} need to be revisited with an investigation of the $^{12}$C/$^{13}$C ratios of the stars classified as RC giants.

Planetary accretion can also increase the surface Li abundance of a star, as proposed by \citet{AguileraGomez2016} to explain MG\,340 and MG\,591. For evolved giants, planet accretion is expected to have only a mild and short‑lived impact on Li, with final A(Li) $<$ 1.50 \citep{Soares-Furtado2021}. It should also leave a signature on refractory elements that can persist if engulfment occurs late \citep{Behmard2023}. Using \emph{Gaia-ESO} abundances, we examined the chemical patterns of all Trumpler\,20 giants and found no clear outliers, apart from the Eu-rich star \citep{VanderSwaelmen2023} mentioned in the Introduction. Engulfment should further produce spin-up and IR excess \citep{Stephan2020}, neither of which is observed in our two stars. It is also unclear whether planet accretion can explain high $^{12}$C/$^{13}$C, since engulfment should only weakly affect volatile elements such as carbon \citep[see][and references therein]{Spina2024}. We cannot rule out engulfment, but we argue that the absence of supporting indicators makes it unlikely.

A final possibility is Li pollution produced in connection with the pulsar that may be present in the cluster. For example, \citet{ClaytonDwek1976} raised the possibility of Li production by collision between alpha particles around newly born pulsars. Alternatively, it has also been suggested that Li could be produced by the neutrino process in supernova explosions \citep{Yoshida2004}. Although interesting, the association of the pulsar with the cluster is only tentative, as the radio pulse was observed only once \citep{Zhang2025}. 

\section{Summary}
\label{sec:summary}

In this work, we re-examined the nature of two giants in the open cluster Trumpler\,20 that have a relatively high Li, A(Li) $\sim$ 1.20–1.30~dex. We performed a line-by-line differential analysis of the two giants relative to two Li-depleted cluster stars at a similar evolutionary stage. Using follow-up observations, aimed at extending the wavelength range of previously available data, we measured the abundances of C and N and the $^{12}$C/$^{13}$C ratio to probe their internal mixing history. We also measured magnetic activity using the Ca\,H and K lines and searched for IR excess. All four stars show complex, difficult-to-interpret mixing histories. The stellar evolution models used for comparison do not explain all mixing tracers in a consistent way.

The $^{12}$C/$^{13}$C and C/N ratios show that all four giants are still during or below the luminosity bump phase. They show no signs of the extra mixing that is usually attributed to thermohaline mixing in that phase. The two stars with high Li show no signs of rotation-induced mixing and seem to be evolving as expected by standard stellar evolution models. However, they have $^{12}$C/$^{13}$C ratios that are higher than the model expectations. They seem to have dredged-up less $^{13}$C than expected. Tailored modelling of these stars is needed to confirm the relevance of the discrepancy.

The giants with high Li were previously identified as peculiar by \citet{Smiljanic2016} among a sample of 38 giants, in which all other objects show Li depletion with A(Li) $\leq$ 0.77~dex. \citet{Smiljanic2016} suggested that these two giants descend from magnetic Ap-type main-sequence stars, whose strong magnetic fields could inhibit extra mixing, following the scenario of \citet{CharbonnelZahn2007}. Here, we found that the four giants have a similar magnetic activity at weak to moderate levels, indicating that magnetic inhibition of extra mixing is probably not the explanation for these stars.

We also show that the effect of rotation-induced mixing needed to explain the Li depletion in the comparison giants, MG\,292 and MG\,399, is stronger than what is required by their C/N and $^{12}$C/$^{13}$C ratios. These two stars show clear IR excess, and therefore we suggest that they have accreted planetary material in the past, possibly during the main sequence. As shown in the literature, this accreted material can induce thermohaline mixing which will result in a strong depletion of Li \citep{Sevilla2022}. However, we also note here that several other giants in Trumpler\,20 show strong Li depletion. It may be an implausible explanation to assume that all have engulfed planets in the past.

Finally, we also find that two giants (MG\,340 and MG\,399), initially assumed to be in the RC, have C/N ratios inconsistent with that evolutionary phase. We interpret them as first-ascent RGB stars still undergoing the first dredge-up. This suggests that the apparent dual RC of Trumpler\,20 may actually be a mixture of RC stars and first-ascent giants. A comprehensive study of C/N and $^{12}$C/$^{13}$C in all Trumpler\,20 giants is required to clarify the evolutionary status of its giant star population. Such measurements are, in principle, available in the APOGEE Data Release~17 \citep{Abdurrouf2022} and its re-analysis by \citet{Hayes2022}. Unfortunately, as shown in Figs.~\ref{fig:apogeecn}, \ref{fig:bawlascn}, and \ref{fig:bawlas1213}, these results appear unreliable, showing a large scatter that prevents robust conclusions from being drawn. A careful extension of our investigation to the remaining giants in Trumpler\,20 could transform this cluster into an important benchmark for stellar evolution models.

\begin{acknowledgements}
RS and HE acknowledge the support from the National Science Centre, Poland, research grant 2024/52/L/ST9/00220. 
AF acknowledges funding from the Large Grant INAF-2024 `Spectral Key features of Young stellar objects: Wind-Accretion LinKs Explored in the infraRed (SKYWALKER)'.
AD, \v{S}M, MA, CVV, BB, B\'C and VB acknowledge the support from the Research Council of Lithuania, research grant S-LL-24-4. 
AB acknowledges partial support from INAF MiniGrant 2022 (High resolution spectroscopy of open clusters).
This publication makes use of VOSA, developed under the Spanish Virtual Observatory (https://svo.cab.inta-csic.es) project funded by MCIN/AEI/10.13039/501100011033/ through grant PID2020-112949GB-I00. This research has made use of: NASA’s Astrophysics Data System Bibliographic Services; the SIMBAD database, operated at CDS, Strasbourg, France; the VizieR catalogue access tool, CDS, Strasbourg, France. The original description of the VizieR service was published in \citet{vizier2000}. NOIRLab IRAF is distributed by the Community Science and Data Center at NSF NOIRLab, which is managed by the Association of Universities for Research in Astronomy (AURA) under a cooperative agreement with the U.S. National Science Foundation. This work has made use of data from the European Space Agency (ESA) mission {\it Gaia} (\url{https://www.cosmos.esa.int/gaia}), processed by the {\it Gaia} Data Processing and Analysis Consortium (DPAC,
\url{https://www.cosmos.esa.int/web/gaia/dpac/consortium}). Funding for the DPAC has been provided by national institutions, in particular the institutions participating in the {\it Gaia} Multilateral Agreement.
\end{acknowledgements}

\bibliographystyle{aa}        
\bibliography{smiljanic} 

\begin{appendix}\label{AppA}

\section{Atmospheric parameters with \rotfit }\label{app:rotfit}

\begin{table}[ht]
\begin{center}    
    \caption{Stellar parameters derived with \rotfit.}\label{Tab:param}
    \small
\begin{tabular}{crrccrrc}
\hline\hline
\noalign{\smallskip}
  ID   & \teff &  err & \logg  & err & \feh  & err &  SpT   \\ 
   &   ~~(K) & (K)  &  &    &  & \\  
\noalign{\smallskip}
\hline
\noalign{\smallskip}
 MG\,292 &  4540 &  59 & 2.54 & 0.23 & 0.13 & 0.10 &  K2III \\     
 MG\,340 &  4787 & 103 & 2.81 & 0.24 & 0.07 & 0.09 &  K0III \\  
 MG\,399 &  4710 & 113 & 2.70 & 0.16 & 0.06 & 0.11 & K1.5III \\ 
 MG\,591 &  4545 &  66 & 2.60 & 0.18 & 0.14 & 0.10 & K2III \\
\noalign{\smallskip}
\hline
\end{tabular}
\end{center}
\end{table}

As a sanity check, we have also used the code \rotfit\ \citep[e.g.][]{Frasca2006} to measure \teff, \logg, and \feh, also estimating the projected rotational velocity (\vsini) in the process. The version of the code adopted for the \textit{Gaia}-ESO Survey \citep[e.g.][]{Frasca2015, Lanzafame2015} was used. The template grid is the same as that used by the OACT (Osservatorio Astrofisico di Catania) node within \textit{Gaia}-ESO and is composed of high-resolution spectra of slowly rotating stars (\vsini\,$\leq3$\,\kms) with a low activity level and known stellar parameters. These spectra were retrieved from the ELODIE archive \citep[R $\simeq$ 42\,000,][]{Moultaka2004}.

For this task, we used only the red arm of the UVES spectra in the wavelength range 5700--6800\,\AA, splitting them into eleven segments of 100\,\AA\ each, which were independently analysed. The final parameters reported in Table~\ref{Tab:param} are the weighted averages of those of the individual segment analysis, as described in detail in \citet{Frasca2015} and \citet{Lanzafame2015} to which the reader is referred for further details. All stars were found to be slow rotators with \vsini~$\leq$ 3.0 \kms. The resolution and sampling of the UVES spectra do not allow us to measure \vsini\ smaller than 3\,\kms, as also discussed in the works mentioned above. 

The values obtained with \rotfit\ confirm that the pairs MG\,292/MG\,591 and MG\,340/MG\,399 have similar atmospheric parameters. The values of the parameters are mostly in agreement, within one or two $\sigma$, with the \textit{Gaia}-ESO results, with the largest differences seen for the star MG\,591. Similarly, there is some difference between the \rotfit\ results and what was obtained in the differential analysis for MG\,591. The latter is closer to the \textit{Gaia}-ESO parameters, but with slightly higher value of $\log{g}$. For our purposes, we will use the results of the differential analysis, for their higher precision, and are reassured that \rotfit\ confirms the similarity between the giants.

\FloatBarrier

\section{Additional plots}\label{app:plots}

   \begin{figure*}
        \centering
    \includegraphics[width=9cm]{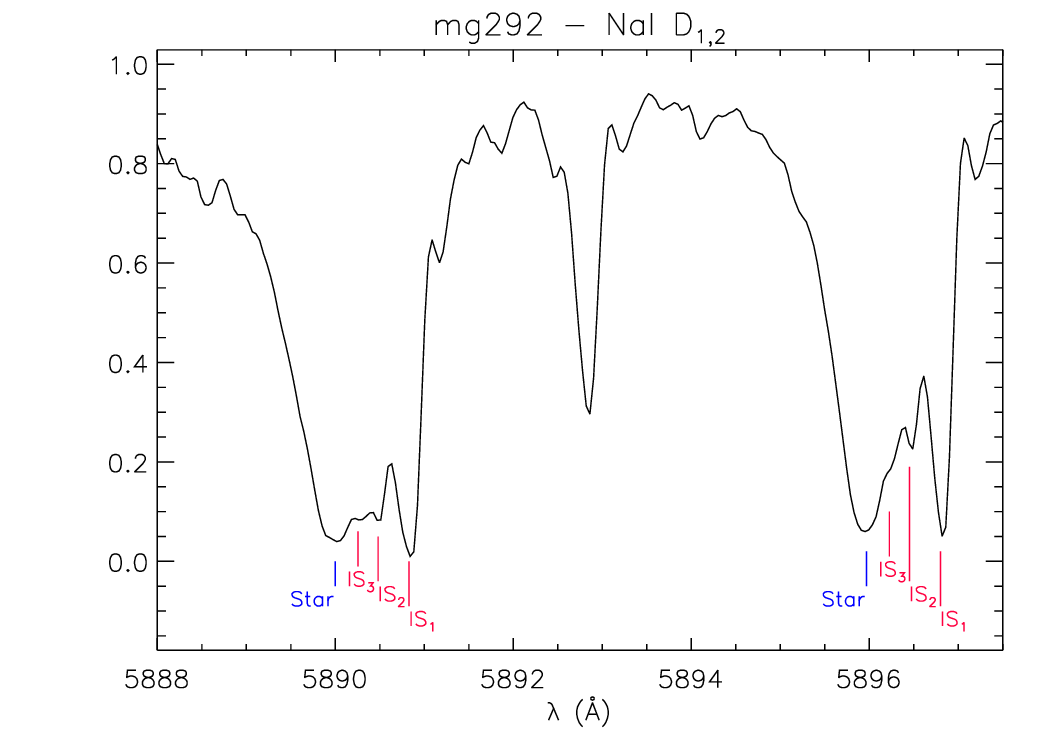}
    \includegraphics[width=9cm]{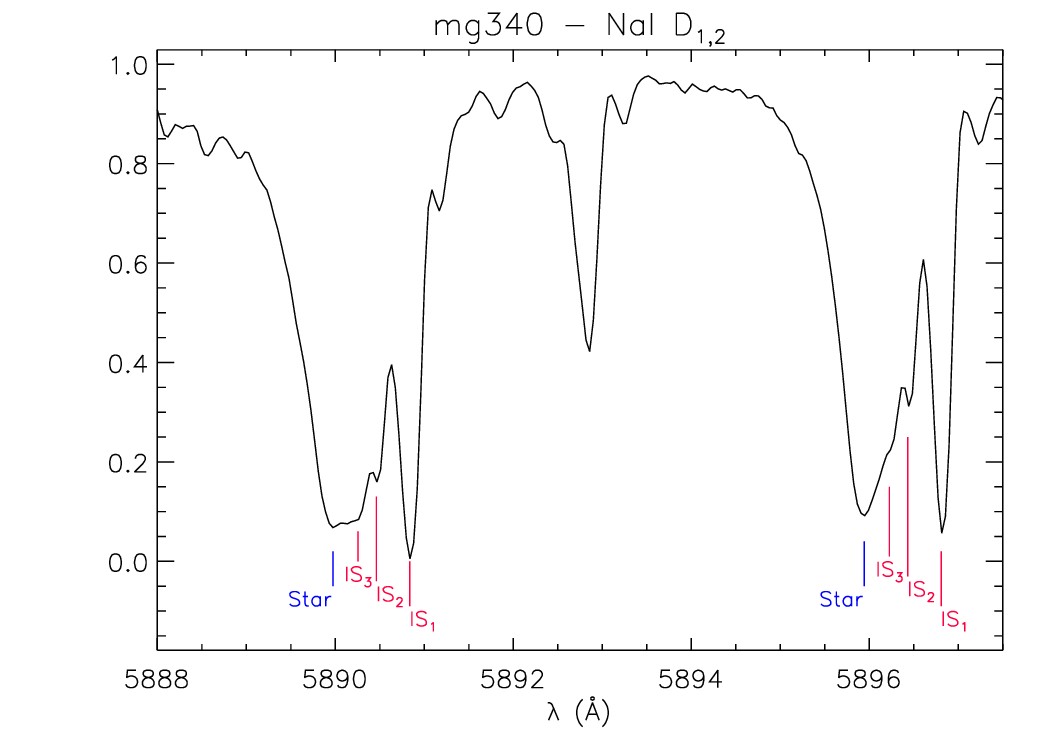}
    \includegraphics[width=9cm]{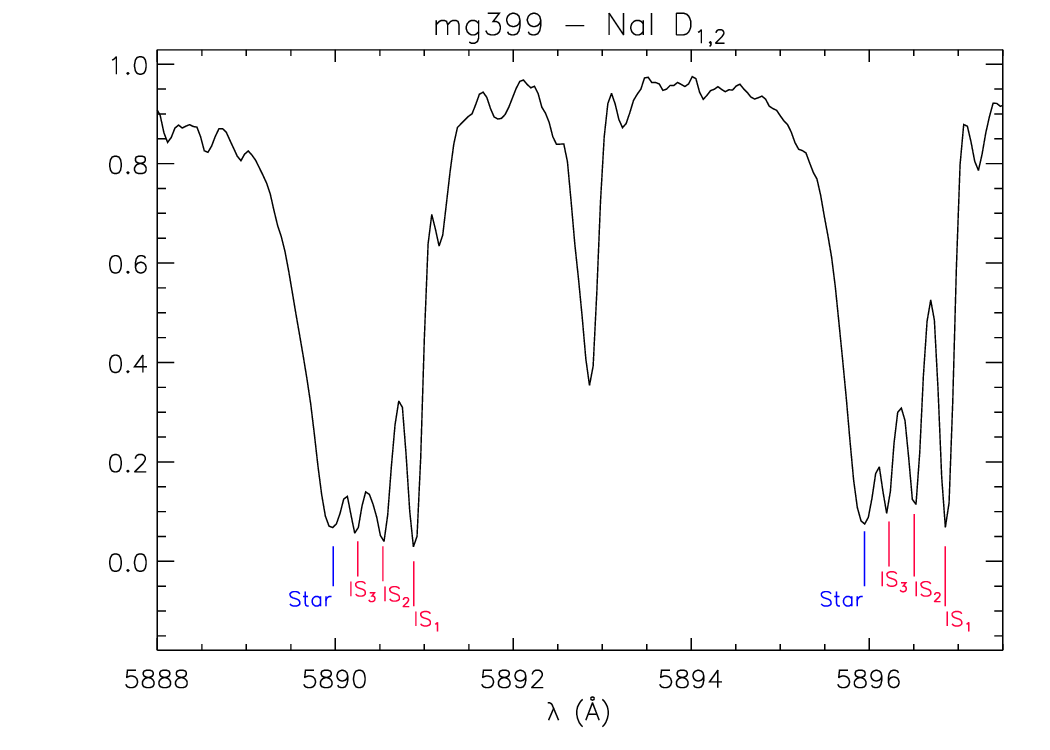}
    \includegraphics[width=9cm]{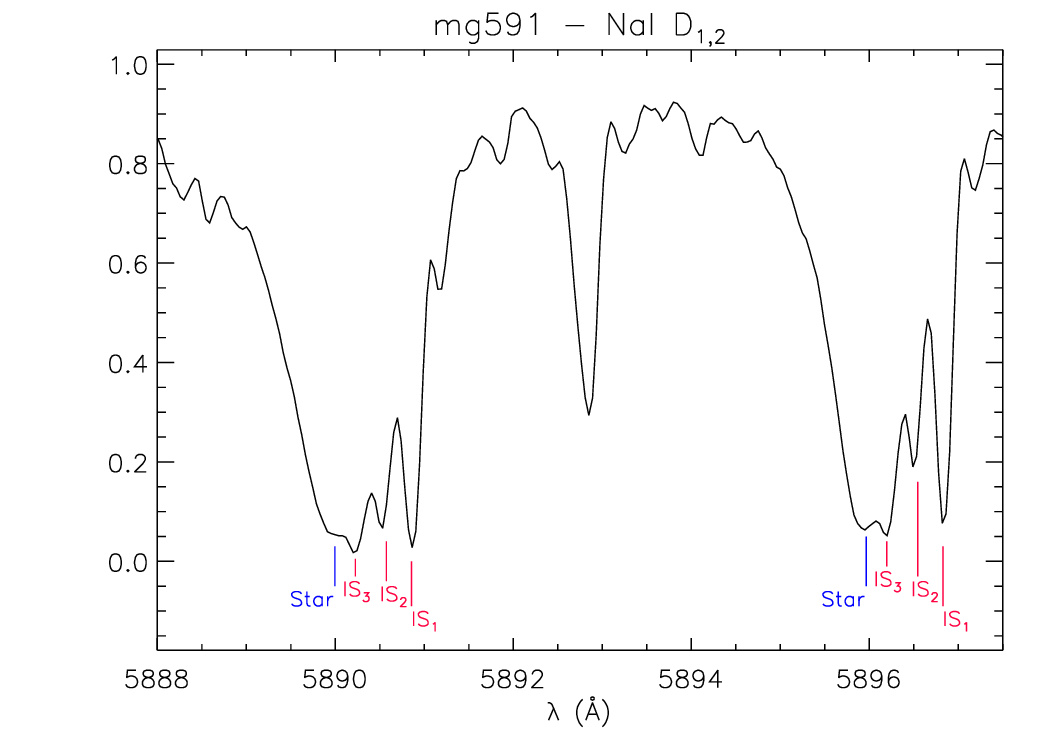}
    \caption{UVES spectra of the four giants in the region of the \ion{Na}{i}\,D doublet with the stellar and IS absorption components marked with blue and red vertical ticks, respectively.}
    \label{Fig:NaI}%
    \end{figure*}

\begin{figure}
    \centering
    \includegraphics[width=9cm]{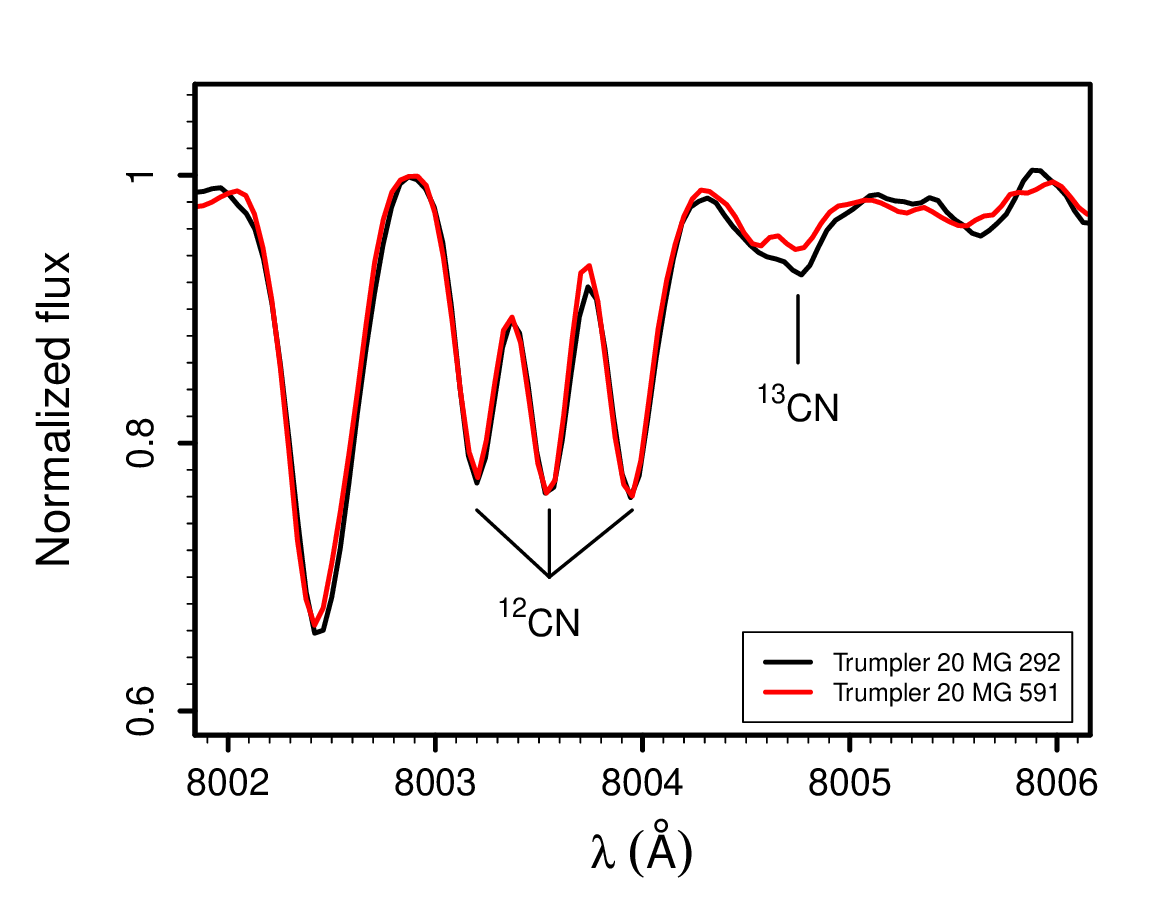}
    \caption{Direct comparison of the stellar spectra around the $^{13}$CN feature for stars MG\,292 and MG\,591.}
    \label{fig:13c_292_591}
\end{figure}

\begin{figure}
    \centering
    \includegraphics[width=9cm]{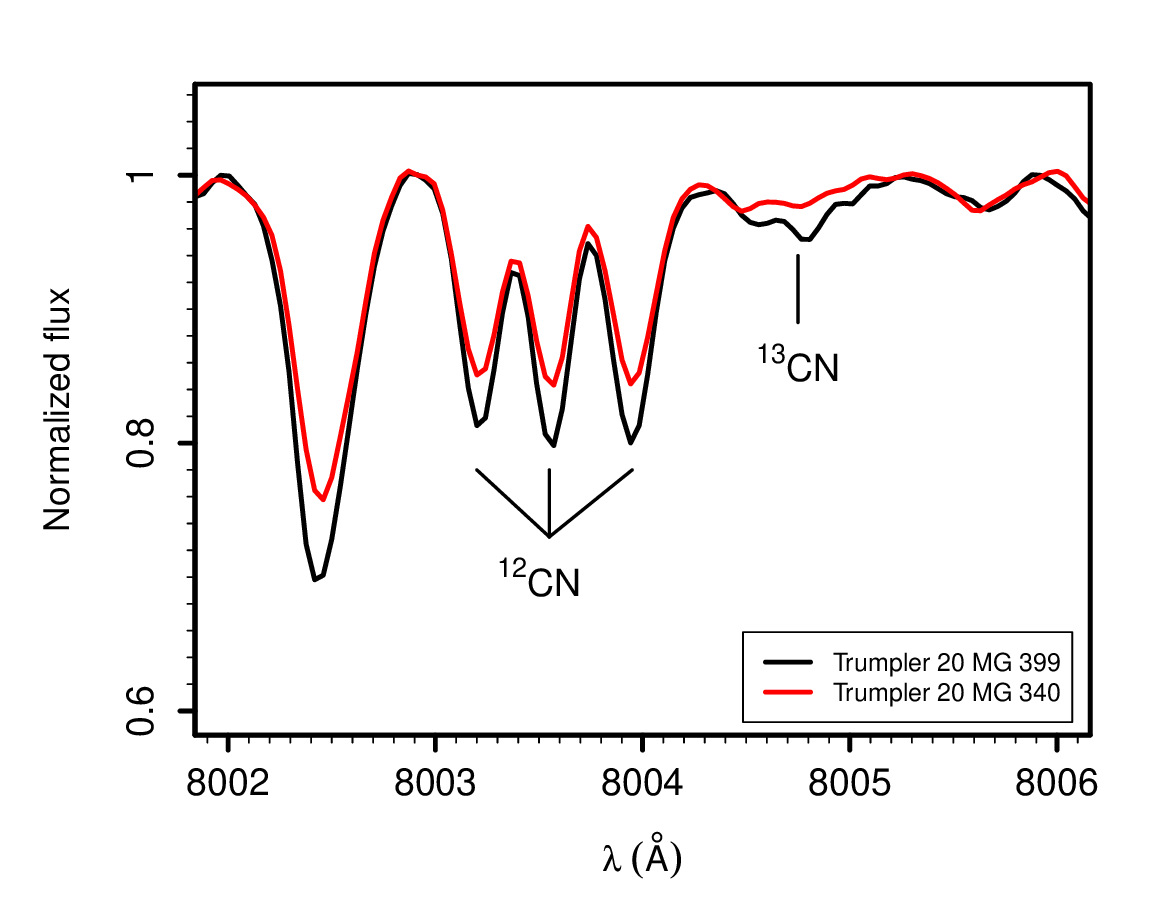}
    \caption{Direct comparison of the stellar spectra around the $^{13}$CN feature for stars MG\,340 and MG\,399.}
    \label{fig:13c_340_399}
\end{figure}

\begin{figure*}
    \centering
    \includegraphics[width=8.5cm]{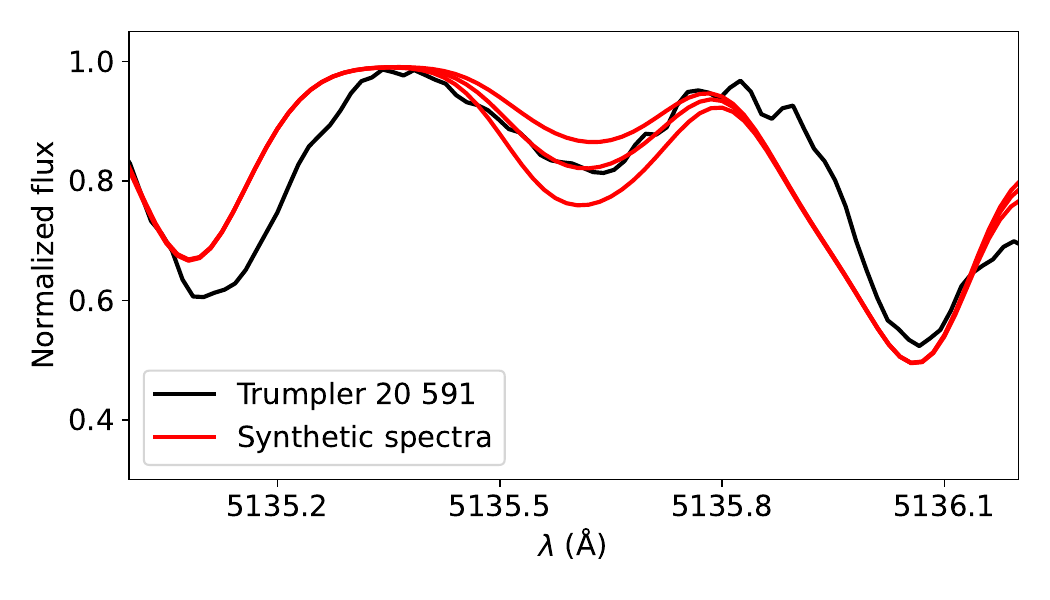}
    \includegraphics[width=8.5cm]{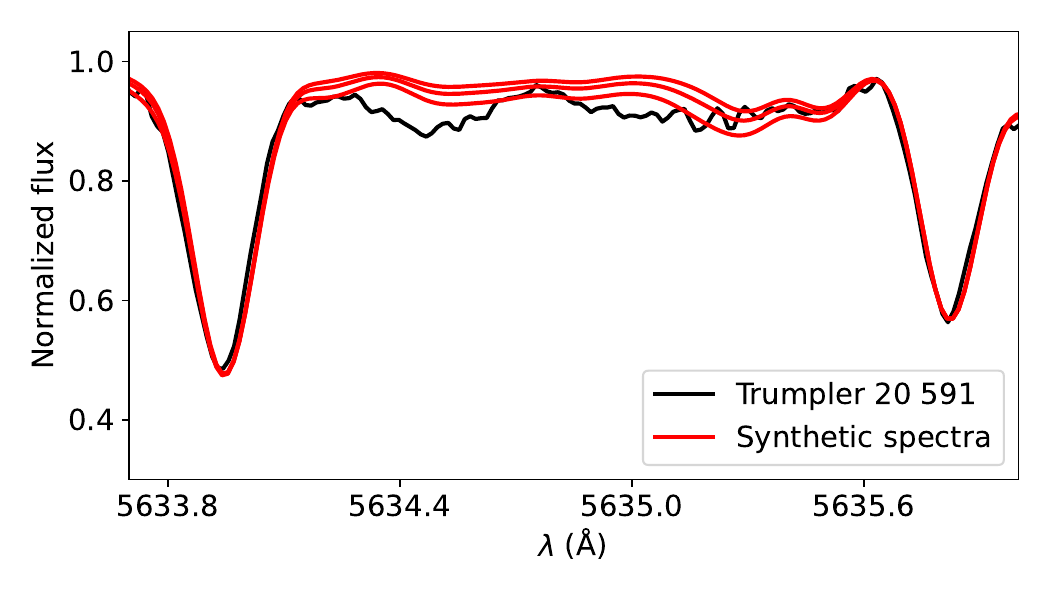}
    \caption{Example of the fit to the C$_2$ molecular lines in star MG 591.}
    \label{fig:c2_591}
\end{figure*}

    \begin{figure*}
        \centering
        \includegraphics[width=9cm]{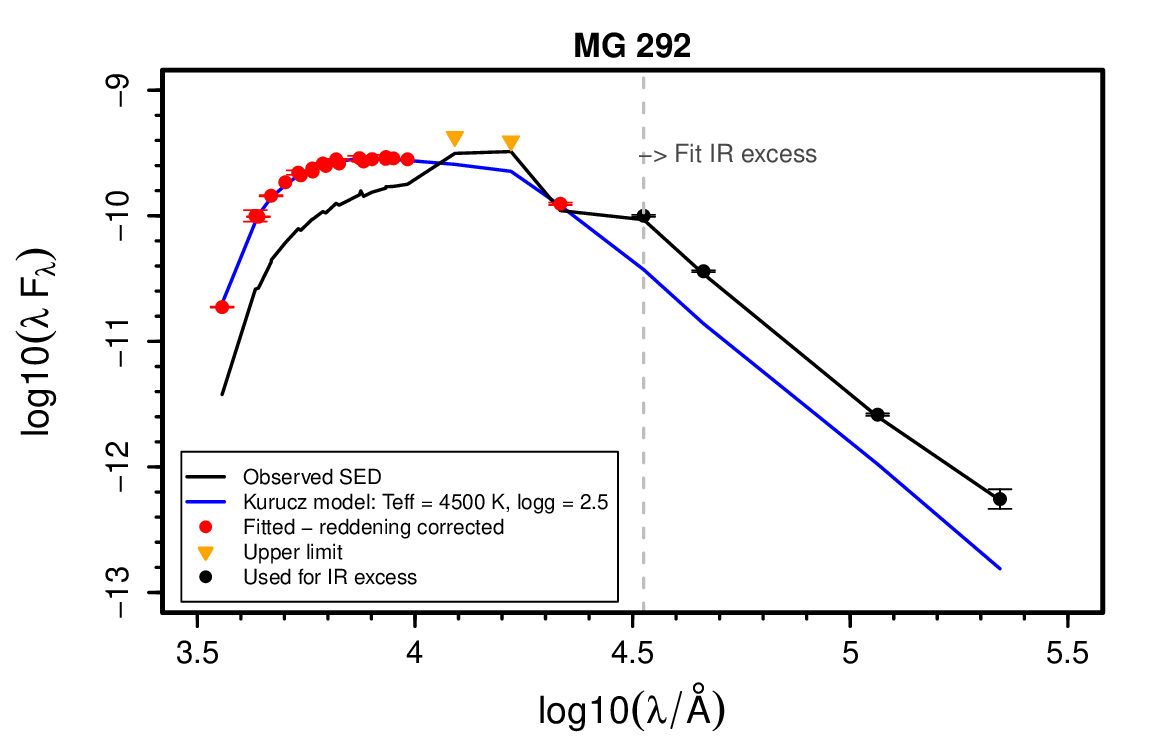}
        \includegraphics[width=9cm]{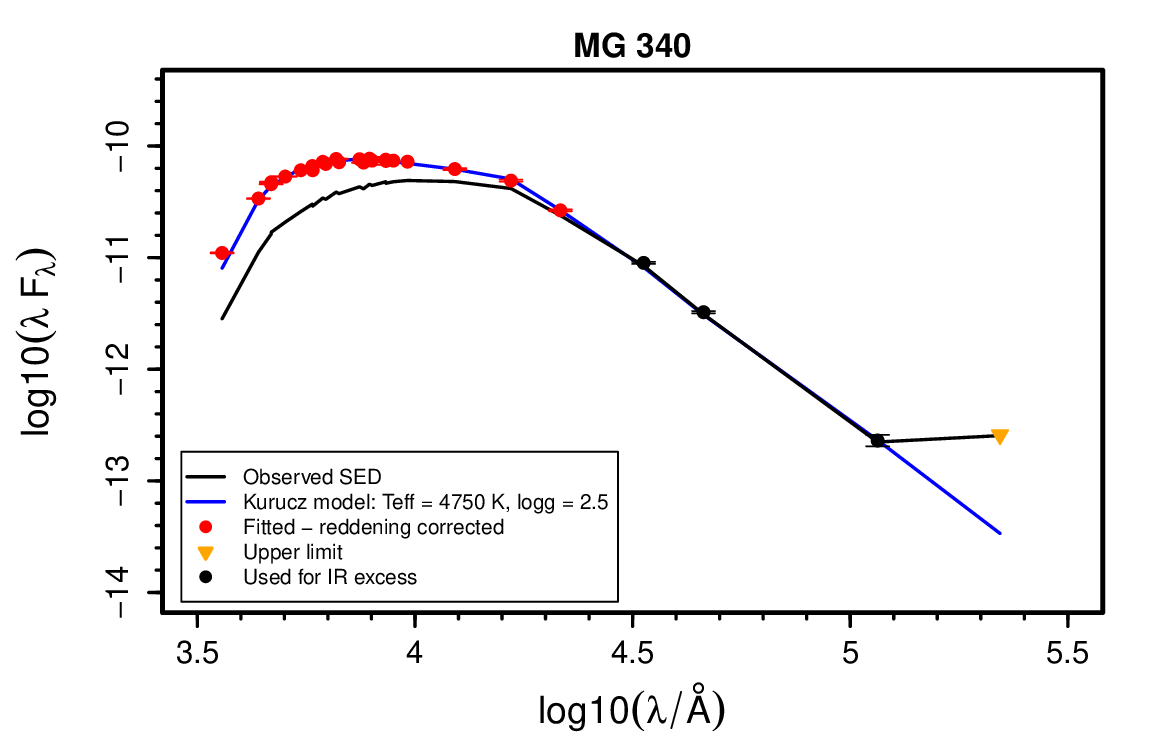}
        \includegraphics[width=9cm]{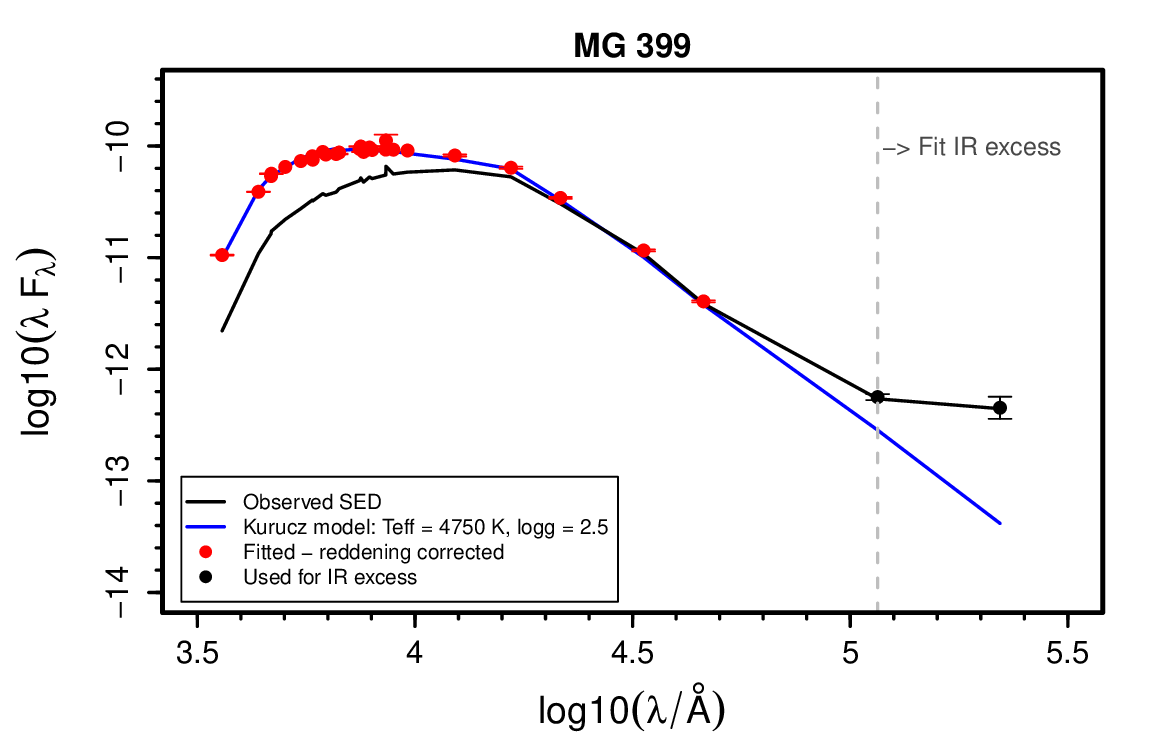}
        \includegraphics[width=9cm]{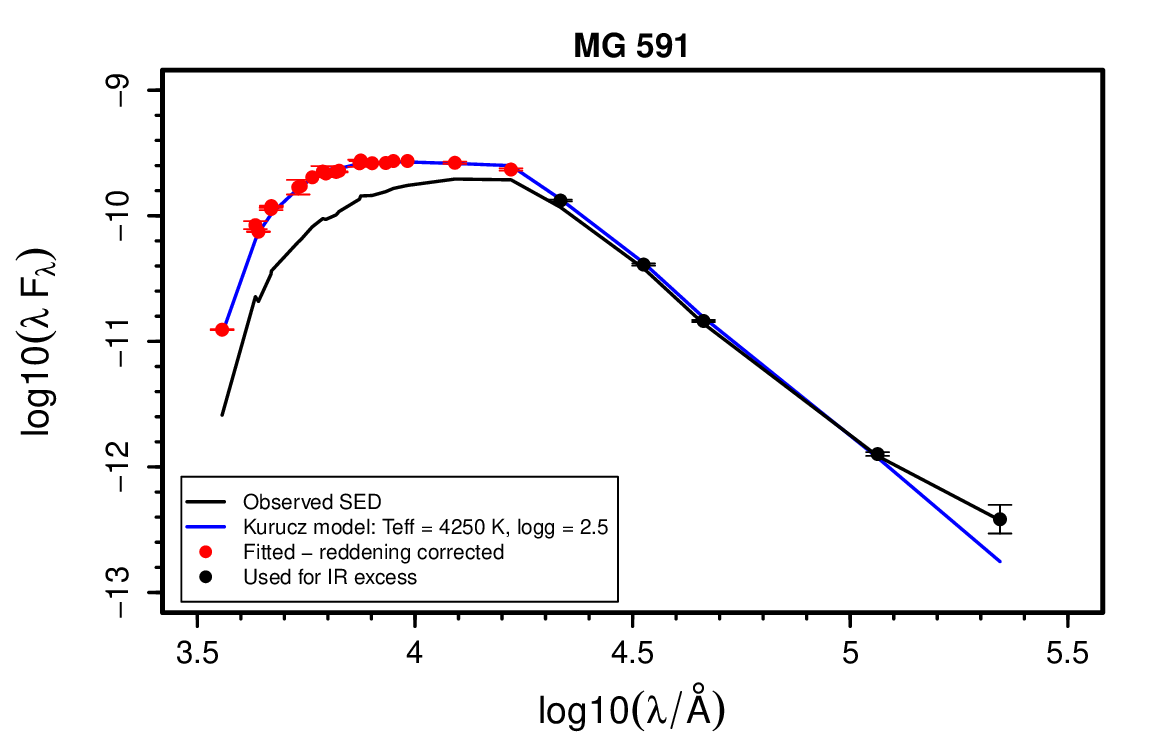}
        \caption{Results of the SED fitting using VOSA. Clear IR excess was found for MG 292 (top left) starting at $W1$ and for MG 399 (bottom left) starting at $W3$. For MG 340 (top right) no excess was found, but note that $W4$ is an upper limit. For MG\,591 (bottom right), the flux at $W4$ deviates from the model, but this was not considered as a clear detection.}
        \label{fig:sed}
    \end{figure*}

   \begin{figure}
        \centering
        \includegraphics[width=9cm]{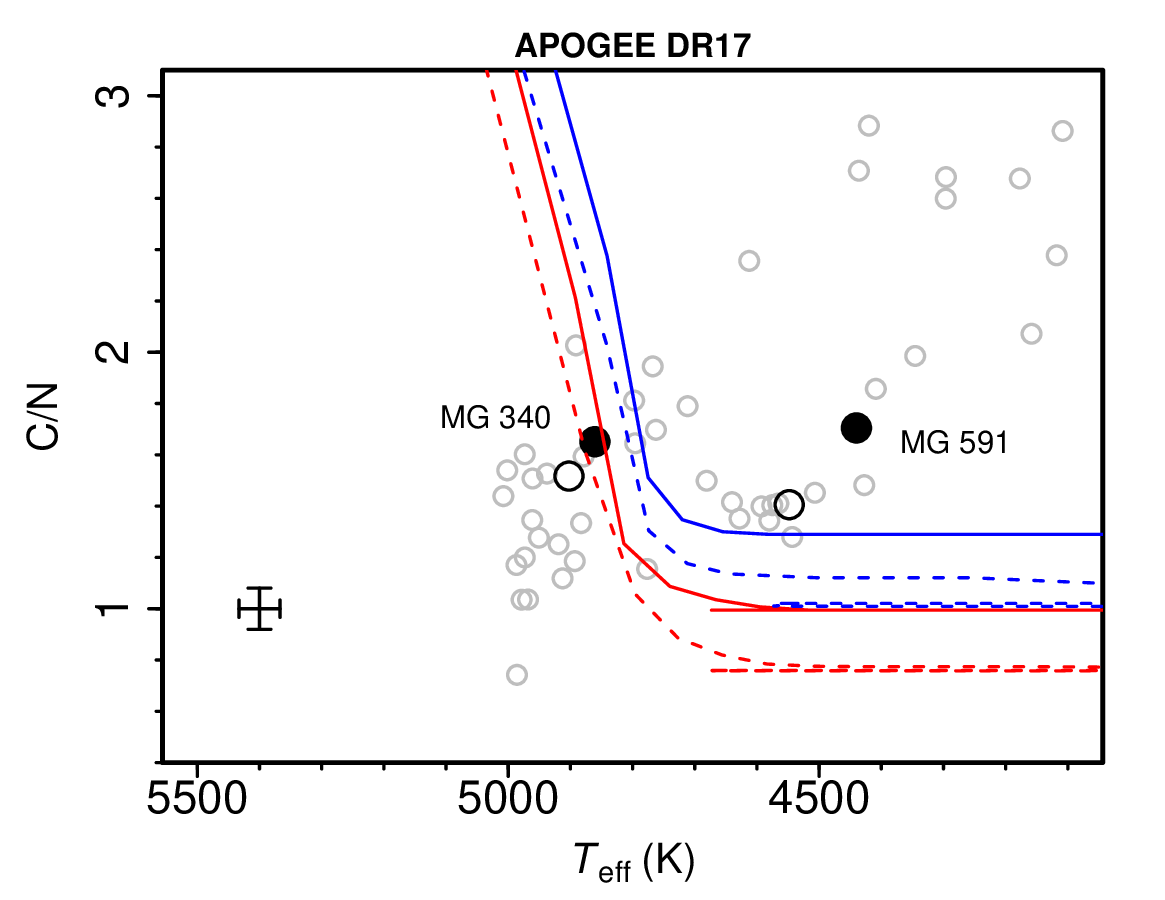}
        \caption{Abundances of C and N from APOGEE DR17 \citep{Abdurrouf2022}. Symbols and lines are as in Fig. \ref{fig:cn}.}
        \label{fig:apogeecn}
    \end{figure}

   \begin{figure}
        \centering
        \includegraphics[width=9cm]{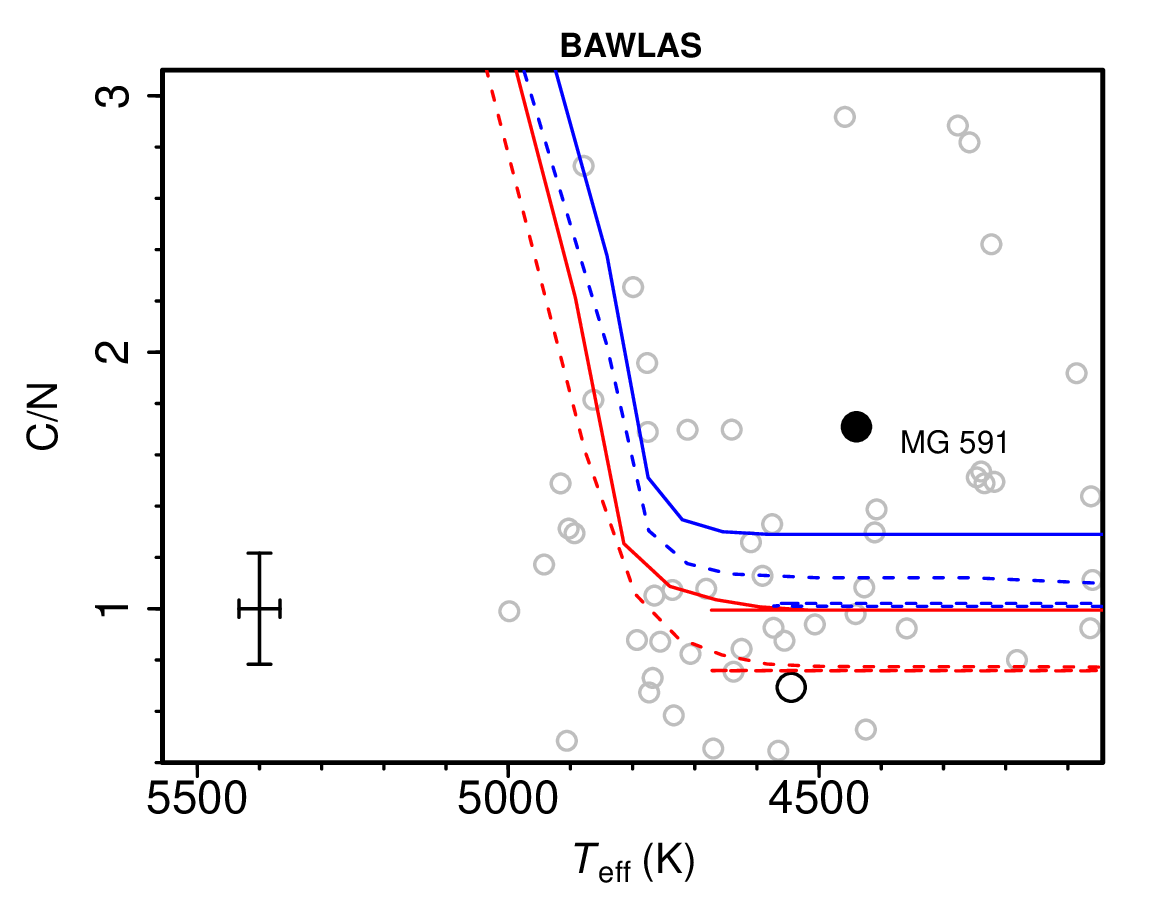}
        \caption{Abundances of C and N from the BACCHUS Analysis of Weak Lines in APOGEE Spectra \citep[BAWLAS,][]{Hayes2022}. Symbols and lines are as in Fig. \ref{fig:cn}.}
        \label{fig:bawlascn}
    \end{figure}

   \begin{figure}
        \centering
        \includegraphics[width=9cm]{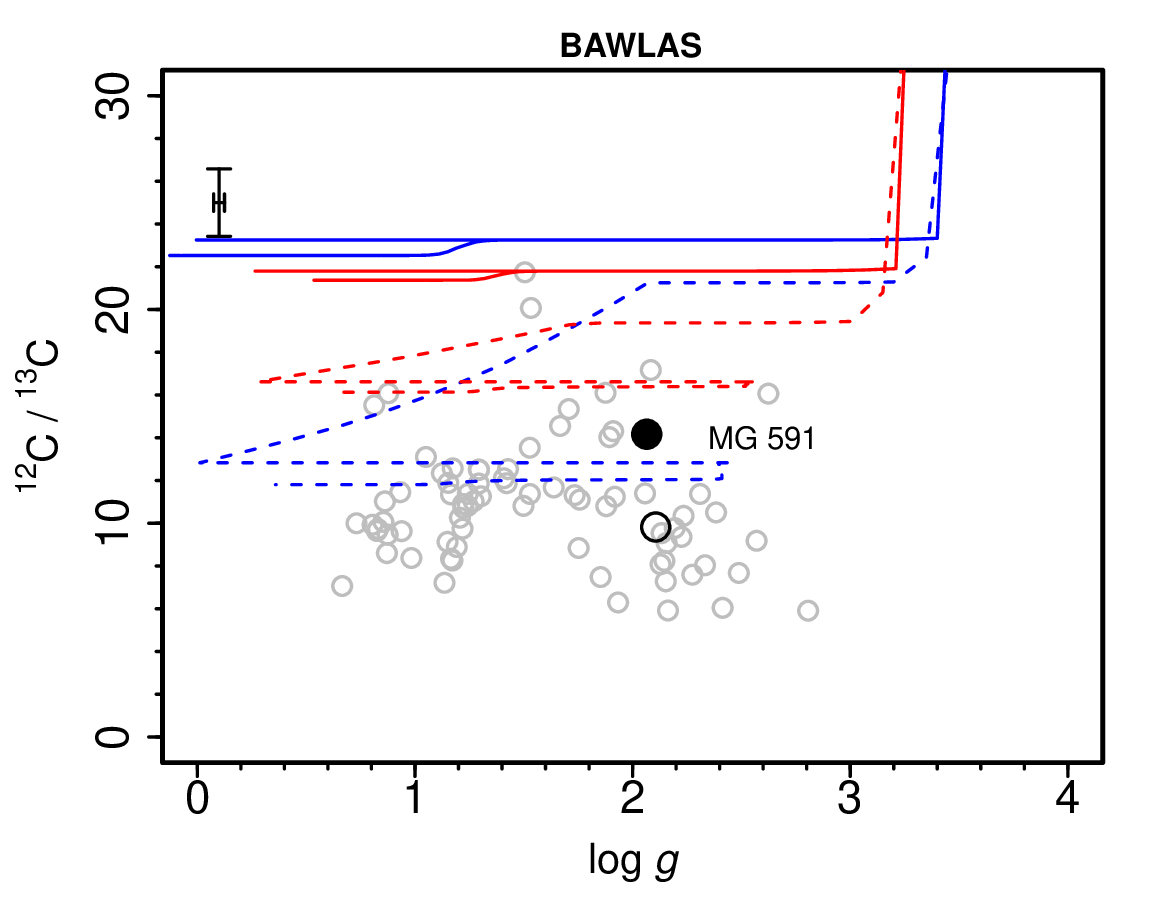}
        \caption{Carbon isotopic ratios from \citet{Hayes2022}. Symbols and lines are as in Fig. \ref{fig:cn}}
        \label{fig:bawlas1213}
    \end{figure}

\end{appendix}

\end{document}